\documentclass[journal]{IEEEtran}
\usepackage{amsmath,amssymb,mathtools,bm,amsthm}
\usepackage{graphicx}
\usepackage{float}
\usepackage{cite,xcolor}
\usepackage{url}
\usepackage{booktabs}
\usepackage{tabularx,enumitem}
\usepackage{hyperref}
\hypersetup{hidelinks}

\theoremstyle{plain}
\newtheorem{theorem}{Theorem}
\newtheorem{proposition}{Proposition}
\newtheorem{remark}{Remark}
\theoremstyle{definition}
\newtheorem{definition}{Definition}

\newcommand{\R}{\mathbb{R}}
\newcommand{\C}{\mathbb{C}}
\newcommand{\rank}{\operatorname{rank}}
\newcommand{\sinc}{\operatorname{sinc}}

\title{Task-Preserving Embodied Communication through Multirotor Actuation}

\author{Yewen Cao, Zheyan Qu, Yulin Shao%
\thanks{The authors are with the Department of Electrical and Computer Engineering, The University of Hong Kong, Hong Kong, China.}%
\thanks{An accompanying video demonstration of task-preserving embodied communication, developed using an integrated NVIDIA Isaac-Sionna platform, is available at \url{https://github.com/hku-icl/TaskEC}.
}
}

\begin{document}
\maketitle

\begin{abstract}
An unmanned aerial vehicle (UAV) can communicate even without transmitting a data-bearing radio signal. By deliberately choosing between two positions, it can convey a bit that a remote camera or radar reads simply by observing its location.
This is the principle of embodied communication: information is carried by an agent's physical actions and recovered through sensing, offering an alternative when active wireless transmission is unavailable or undesirable.
However, an agent cannot freely devote its actions to communication, as they must also fulfill its primary control task.
This paper develops task-preserving embodied communication through multirotor actuation, exploiting the fact that different rotor-speed allocations can produce the same commanded thrust and body torques while altering their micro-Doppler signatures in reflected radio signals.
Yet, decoding these messages is challenging because the receiver cannot associate observed rotor frequencies with individual rotors, and these frequencies also vary with unknown, time-varying flight-control commands. Consequently, each message corresponds to a family of possible sensing signatures rather than a unique one. We develop a control-profiled set-matching receiver that decodes messages from unlabeled blade-pass-frequency sets without identifying individual rotors or estimating the control trajectory.
We establish finite-observation identifiability and robust detection guarantees, and formulate a codebook optimization that maximizes worst-case sensing distinguishability under actuator and switching constraints.
Numerical results reveal that greater actuation redundancy does not necessarily improve communication reliability, highlighting the importance of both physical feasibility and sensing distinguishability.
\end{abstract}

\begin{IEEEkeywords}
Embodied communication,
multirotor UAVs,
micro-Doppler sensing,
ISAC,
control redundancy.
\end{IEEEkeywords}

\section{Introduction}

The rise of embodied intelligence is reshaping not only what wireless networks connect, but also how information can be conveyed \cite{Chen2021WirelessMultirobot,shao2024theory}.
Beyond conventional wireless devices, emerging networks increasingly connect embodied agents, such as robots and unmanned aerial vehicles (UAVs), that can physically move and interact with their surroundings \cite{Liu2025EmbodiedIntelligence}.
Meanwhile, receiving infrastructure is gaining sensing capabilities, ranging from radio-frequency (RF) sensing to cameras and infrared sensors, that enable it to observe these physical actions \cite{Liu2022ISAC,Zhang2026ISACEvolution,zhang2024optical}.

The convergence of these capabilities creates a new communication opportunity: an agent can convey information \emph{without} actively transmitting a dedicated communication signal \cite{Shao2026Embodied,Loizou2021Implicit,Ciattaglia2026BringVibes}.
For example, a UAV may represent binary messages $0$ and $1$ by occupying two different positions, allowing a sensing receiver to recover the message simply by observing its location.
Here, information is conveyed through what the agent does, rather than what it transmits.
This emerging paradigm, termed \emph{embodied communication}, transforms an agent's physical actions into information carriers and the receiver's sensing capability into a communication channel \cite{Shao2026Embodied,Nishimura2018Motion,Lei2026NearFieldEmbodied,Fulton2022Motion,Cao2026Networked}.
It is particularly appealing when conventional wireless transmission is unavailable or undesirable, such as for agents without radio transmitters \cite{Loizou2021Implicit}, radio-silent operations \cite{Xia2017RadioSilence}, or intermittent wireless connectivity where sensing remains possible \cite{Zhang2026MoCom,Park2018WirelessControl}.

However, communicating through physical actions does not make those actions freely selectable.
An embodied agent typically operates to accomplish a primary task, such as navigation \cite{Liu2025EmbodiedIntelligence}, stabilization \cite{Mahony2012Multirotor}, or manipulation \cite{Nakamura1987TaskPriority}.
Its physical actions must first satisfy the requirements of this task and cannot be arbitrarily devoted to communication.
For example, a UAV following a prescribed trajectory cannot freely move between different positions to transmit information.
Existing embodied communication studies have primarily investigated the distinguishability, reliability, and capacity of communication through selectable physical states \cite{Shao2026Embodied,Lei2026NearFieldEmbodied,Cao2026Networked,Nishimura2018Motion,Zhang2026MoCom,Fulton2022Motion}.
Yet, when an embodied agent is engaged in an ongoing control task, its physical states are not freely selectable for communication.
This raises a fundamental question: \emph{How can an embodied agent communicate through its physical actions while preserving the control output required by its primary task?}

In this paper, we investigate \emph{task-preserving} embodied communication, where information is modulated onto physical variations that preserve the control output required by the agent's primary task.
The key idea is to exploit actuation redundancy \cite{Johansen2013ControlAllocation,Li2023NullSpace}: an agent may realize the same control action in multiple ways, and these realizations can produce different physical signatures observable to an external receiver.
Such variations are equivalent from the perspective of control but potentially distinguishable from the perspective of sensing.
This offers an opportunity to convey information by varying how a required control action is realized, without modifying the control action itself.

We develop this principle in multirotor UAVs communicating with an RF sensing-enabled base station (BS).
In a multirotor with redundant actuation, different rotor-speed allocations can generate the same total thrust and body torques \cite{Ducard2011MultirotorAllocation,Su2021NullspaceAllocation}, while producing different blade-pass frequencies (BPFs) and potentially distinguishable RF micro-Doppler signatures \cite{Chen2006MicroDoppler,Wei2025RotorISAC}.
The UAV may therefore embed information in its internal rotor actuation without altering the commanded control output or generating a dedicated communication waveform.

Despite this appealing principle, turning control redundancy into a reliable communication channel is far from straightforward.
Three fundamental challenges arise.
\begin{itemize}[leftmargin=0.4cm]
    \item First, communication symbols must be constructed from actuator variations that preserve the required control output, even as the UAV's flight-control commands evolve and communication symbols are switched.
    \item Second, control-equivalent physical configurations are not necessarily distinguishable at the sensing receiver. The BS observes superimposed rotor echoes from which BPFs cannot generally be associated with individual rotors, and multiple rotors may share the same frequency. Moreover, the observed frequencies depend not only on the transmitted message but also on the UAV's unknown and time-varying control commands \cite{Ducard2011MultirotorAllocation,Chen2006MicroDoppler}. Consequently, a message does not have a unique sensing signature, and different messages may produce overlapping observations. Reliable detection must therefore overcome both rotor identity ambiguity and control-induced observation uncertainty.
    \item Third, communication must respect the physical limitations of the actuators \cite{Bangura2014Power,Johansen2013ControlAllocation}. Rotor speeds cannot change arbitrarily or instantaneously, restricting both the feasible communication symbols and their transition times.
\end{itemize}
Together, these challenges require a communication design that simultaneously accounts for control preservation, sensing distinguishability, and actuator feasibility.

To address these challenges, we make the following contributions:
\begin{enumerate}[leftmargin=0.45cm]
    \item We introduce task-preserving embodied communication, extending embodied communication to agents whose physical actions must simultaneously fulfill a primary control task. Instead of modifying the required control action to convey information, the proposed mechanism exploits different physical realizations of the same control command. We establish this communication mechanism in multirotor UAVs, enabling information transfer through their internal actuation without requiring dedicated information-bearing radio transmissions.
    \item We construct a nullspace-based transmitter that embeds information into the actuation redundancy of multirotor UAVs. We characterize the control-preserving degrees of freedom and establish an exact separation between the control and communication components of rotor allocation. This allows communication symbols to be transmitted and switched without altering the commanded thrust and body torques, even as the UAV's flight-control commands vary over time.
    \item We devise a control-profiled set-matching (CPSM) receiver that addresses two fundamental sensing ambiguities: the unknown association between observed BPFs and individual rotors, and the unknown, time-varying control commands that also affect these frequencies. Without resolving rotor identities or estimating the control command sequence, CPSM represents each message by a family of possible unlabeled frequency sets under admissible control commands and decodes messages through direct set matching across multiple sensing intervals. We establish finite-observation frequency-set identifiability conditions and derive guarantees for robust message detection under these ambiguities.
    \item We develop a reliability-oriented codebook design that jointly accounts for sensing distinguishability and actuator feasibility. We optimize their worst-case distinguishability in the receiver's observation space under unknown control commands, going beyond separation in the transmitter's nullspace alone. By incorporating rotor input magnitude, rate, and symbol-transition constraints, we formulate a physically feasible codebook optimization that maximizes the deterministic detection tolerance established by the CPSM analysis.
\end{enumerate}

Numerical results demonstrate the feasibility of the proposed framework and reveal the interplay among actuation redundancy, sensing distinguishability, and physical constraints.
In particular, a larger control nullspace does not necessarily yield more reliable communication.
The communication resource is ultimately determined not by the amount of actuation redundancy alone, but by how much of that redundancy can be physically realized and reliably distinguished through sensing.

\emph{Related Work}: This work draws on two complementary research directions. On the control side, actuator redundancy has been exploited to pursue secondary objectives without changing the commanded control output \cite{Nakamura1987TaskPriority,Johansen2013ControlAllocation,Su2021NullspaceAllocation,Li2023NullSpace}. Prior studies have also leveraged such redundancy to convey information while performing a primary task \cite{Loizou2021Implicit,Nishimura2018Motion,Fulton2022Motion,Camblor2022TaskConsistent}. However, control-preserving motions are not necessarily distinguishable through sensing. Designing information-bearing actions requires accounting for both control feasibility and sensing distinguishability.

On the sensing side, recent advances in integrated sensing and communication (ISAC) have enabled cellular BSs to extract UAV rotor micro-Doppler signatures from reflected orthogonal frequency-division multiplexing (OFDM) signals \cite{Costa2025DistributedISAC,Wei2025RotorISAC,wei2025feature}.
Yet, the ability to sense rotor frequencies does not directly translate into the ability to decode messages, particularly when rotor identities and flight-control commands are unknown.
The present work bridges these two directions by jointly considering control preservation and sensing distinguishability: information is embedded into control-equivalent rotor allocations, while the signaling design and receiver account for the ambiguities introduced by wireless sensing.

\begin{figure}[!t]
\centering
\includegraphics[width=0.96\columnwidth]{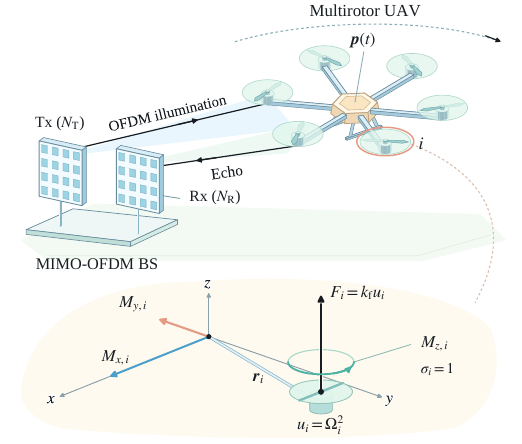}
\caption{System model and rotor contributions to control allocation. A multiple-input multiple-output (MIMO) OFDM BS with $N_{\rm T}$ transmit and $N_{\rm R}$ receive antennas illuminates the multirotor UAV and receives its echo. The lower illustration shows the contribution of rotor $i$, whose input $u_i=\Omega_i^2$ generates thrust $F_i=k_{\rm f}u_i$, roll and pitch torques $M_{x,i}$ and $M_{y,i}$ through the position vector $\bm r_i$, and yaw reaction torque $M_{z,i}=k_{\rm m}u_i$ for the illustrated case $\sigma_i=1$.}
\label{fig:control_allocation}
\end{figure}

\section{System Model}
\label{sec:model}

We consider a multirotor UAV with fixed rotor axes observed by a BS employing multiple-input multiple-output (MIMO) OFDM sensing with colocated transmit and receive arrays \cite{Liu2022ISAC}.
The BS illuminates the UAV and records the reflected signals at its receive elements.
The UAV is controlled through the total thrust and the roll, pitch, and yaw torques.
When the rotor actuation is redundant, multiple rotor input vectors can realize the same control command.
The UAV conveys information by selecting among these equivalent rotor allocations: the total thrust and body torques remain unchanged, while the individual rotor speeds and hence their BPFs and micro-Doppler echoes vary.
The rotor input configuration thus carries the information without requiring the UAV to generate a radio waveform.
The BS recovers the message by sensing the resulting echo variations.

We use a fixed world frame for the BS arrays and UAV motion and a body frame centered at the UAV's center of mass.
Let $\bm p(t)\in\R^3$ denote the UAV position and $\bm Q(t)$ its attitude rotation matrix, which maps vectors from the body frame to the world frame.
The BS antenna positions are specified in the world frame, whereas the rotor positions are fixed in the body frame.

\subsection{Multirotor Model}
\label{subsec:multirotor_model}

Consider a coplanar multirotor with $N$ independently actuated fixed-pitch rotors indexed by $i\in\{1,\ldots,N\}$.
The center of rotor $i$ is fixed at $\bm r_i=[r_{x,i},r_{y,i},0]^{\mathsf T}\in\R^3$ in the body frame.
Its position in the world frame is $\bm p_i(t)=\bm p(t)+\bm Q(t)\bm r_i$.
The body frame rotor indices define the rotor indexing used by the onboard controller and the opposite pairs introduced in Sec.~\ref{sec:nullspace}.
All rotor thrust axes are parallel to the body $z$ axis.

Let $\Omega_i(t)\geq0$ denote the angular speed of rotor $i$.
We use the squared angular speed $u_i(t)=\Omega_i^2(t)$ as the rotor input and collect the inputs in $\bm u(t)=[u_1(t),\ldots,u_N(t)]^{\mathsf T}\in\R^N$.
Let $\bm w(t)=[F(t),M_x(t),M_y(t),M_z(t)]^{\mathsf T}\in\R^4$ contain the total thrust and the roll, pitch, and yaw torques.

Under the quasi-steady model, rotor $i$ generates the thrust $k_{\rm f}u_i(t)$ along the body $z$ axis.
Acting at $\bm r_i$, this thrust contributes $k_{\rm f}r_{y,i}u_i(t)$ and $-k_{\rm f}r_{x,i}u_i(t)$ to the roll and pitch torques, respectively.
The rotor also generates the reaction torque $\sigma_i k_{\rm m}u_i(t)$ about the body $z$ axis, where $k_{\rm f}>0$ and $k_{\rm m}>0$ are the thrust and torque coefficients and $\sigma_i\in\{-1,1\}$ specifies the sign of the yaw torque.
Figure~\ref{fig:control_allocation} illustrates these contributions.

Summing the contributions from all rotors gives the control allocation \cite{Mahony2012Multirotor,Ducard2011MultirotorAllocation}
\begin{equation}
\bm w(t)=\bm B\bm u(t),
\label{eq:control_allocation}
\end{equation}
where
\begin{equation}
\bm B=\left[\left(k_{\rm f},\,k_{\rm f}r_{y,i},\,-k_{\rm f}r_{x,i},\,k_{\rm m}\sigma_i\right)^{\mathsf T}\right]_{i=1}^{N}\in\R^{4\times N}.
\label{eq:allocation_matrix}
\end{equation}
Throughout, $\bm1$ denotes the all-ones vector of the dimension required by the context.

To independently command the total thrust and three body torques, $\bm B$ must have full row rank, i.e., $\rank(\bm B)=4$, which requires $N\geq4$.
If it is rank deficient, some control commands cannot be produced by any rotor input \cite{Ducard2011MultirotorAllocation,Su2021NullspaceAllocation}.
Under the full row rank condition, $\dim\ker(\bm B)=N-4$, so the solutions to \eqref{eq:control_allocation} have $N-4$ degrees of freedom in $\ker(\bm B)$ that vary the individual rotor inputs while preserving the total thrust and body torques.
The rotor input magnitude and rate limits that restrict the use of these degrees of freedom are characterized in Sec.~\ref{sec:analysis}.

Conventional multirotor UAVs commonly employ symmetric configurations with even numbers of rotors, including quadrotors, hexacopters, and octocopters.
Clockwise and counterclockwise rotor rotations are combined to balance the reaction torques about the body vertical axis \cite{Kotarski2023Multirotor}.
We focus on regular coplanar configurations with equally spaced rotors and alternating rotation directions.
For even $N$, the rotors form diametrically opposite pairs, whose control nullspace structure is characterized in Sec.~\ref{sec:nullspace}.

Each rotor has $N_{\rm b}$ identical, uniformly spaced blades.
The blade pattern repeats $N_{\rm b}$ times per revolution, giving the BPF \cite{Martin1990Propeller,Chen2006MicroDoppler}
\begin{equation}
f_i(t)
=
\frac{N_{\rm b}\Omega_i(t)}{2\pi}
=
\kappa\sqrt{u_i(t)},
\qquad
\kappa=\frac{N_{\rm b}}{2\pi}.
\label{eq:bpf}
\end{equation}
For later use, define the squared BPF as
\begin{equation}
g_i(t)=f_i^2(t)=\kappa^2u_i(t).
\label{eq:squared_bpf}
\end{equation}
The linear dependence of $g_i(t)$ on $u_i(t)$ is used later to separate the input variation introduced for communication from the allocation determined by the control command.

\subsection{MIMO-OFDM Sensing Model}
\label{subsec:ofdm_model}

The BS comprises a planar transmit array with $N_{\rm T}$ elements and a planar receive array with $N_{\rm R}$ elements.
Let $\bm p_{{\rm T},p}$ and $\bm p_{{\rm R},a}$ denote their positions in the world frame.
The array centers are $\bar{\bm p}_{\rm T}=N_{\rm T}^{-1}\sum_{p=1}^{N_{\rm T}}\bm p_{{\rm T},p}$ and $\bar{\bm p}_{\rm R}=N_{\rm R}^{-1}\sum_{a=1}^{N_{\rm R}}\bm p_{{\rm R},a}$.
Transmission follows a known periodic time division multiplexing (TDM) schedule, as in MIMO radar with sequential transmission of OFDM pulses \cite{Bai2018OFDMRadar}.
During each OFDM symbol $n$, only element $p_n\in\{1,\ldots,N_{\rm T}\}$ transmits, using all $N_{\rm c}$ active subcarriers, while all receive elements remain active.
The schedule cycles through the $N_{\rm T}$ transmit elements, so the transmitter of every observation is known.

The BS uses $N_{\rm c}$ active subcarriers indexed by $k=0,\ldots,N_{\rm c}-1$, with spacing $\Delta f$.
Let $X_n[k]\in\C\setminus\{0\}$ denote the frequency-domain symbol transmitted by element $p_n$ on subcarrier $k$.
The useful symbol duration is $T_{\rm u}=1/\Delta f$, the cyclic prefix (CP) duration is $T_{\rm cp}$, and the total OFDM symbol duration is $T_{\rm s}=T_{\rm u}+T_{\rm cp}$.
One complete TDM cycle contains $N_{\rm T}$ OFDM symbols and has duration $T_{\rm c}=N_{\rm T}T_{\rm s}$.
Over $nT_{\rm s}\leq t<(n+1)T_{\rm s}$, the transmitted complex baseband waveform is
\[
x_n(t)
=
\frac{1}{\sqrt{N_{\rm c}}}
\sum_{k=0}^{N_{\rm c}-1}
X_n[k]
e^{\jmath2\pi k\Delta f(t-nT_{\rm s}-T_{\rm cp})}.
\]
The interval $nT_{\rm s}\leq t<nT_{\rm s}+T_{\rm cp}$ is the periodic extension that precedes the useful interval \cite{cao2026stepped}.
Taking subcarrier zero as the carrier frequency reference, subcarrier $k$ has frequency $f_k=f_{\rm c}+k\Delta f$, where $f_{\rm c}$ is the frequency of the first active subcarrier.

At frequency $f_k$, let $H_{{\rm b},ap}(f_k,t)$ denote the frequency-domain response of the UAV body from transmit element $p$ to receive element $a$, and let $H_{i,ap}(f_k,t)$ denote the corresponding response of rotor $i$.
The body response represents scattering over the UAV body surface, whereas the rotor response represents scattering from the rotating blades.
Supplementary Section~\ref{app:response_derivation} gives the continuous scattering models.
Here, we develop the factorized rotor response needed for BPF recovery.

For rotor $i$, the exact propagation distance through its center is $D_{i,ap}(t)= \|\bm p_i(t)-\bm p_{{\rm T},p}\|_2+
\|\bm p_{{\rm R},a}-\bm p_i(t)\|_2$.
The variation of $D_{i,ap}(t)$ across the transmit and receive elements determines the spatial response of rotor $i$.
The product $f_kD_{i,ap}(t)$ produces the phase progression across subcarriers.
Separating this rotor center response from the modulation caused by blade rotation, we write
\begin{equation}
H_{i,ap}(f_k,t)
=
\upsilon_{i,ap}(f_k,t)\psi_i(t)+e_{i,ap}(f_k,t),
\label{eq:factorized_rotor_response}
\end{equation}
where $\upsilon_{i,ap}(f_k,t)
=
e^{-\jmath2\pi f_kD_{i,ap}(t)/c_0}$
is the spatial and delay response associated with the center of rotor $i$, and $c_0$ is the propagation speed.
To obtain a blade modulation coefficient common to all transmit elements, receive elements, and subcarriers, we evaluate the blade response at the array centers and the reference frequency $f_{\rm c}$.
The resulting coefficient $\psi_i(t)$ contains the rotor scattering coefficient and the amplitude and phase modulation produced by blade rotation.
The residual $e_{i,ap}(f_k,t)$ accounts for the remaining variation in the blade response across the two apertures and the frequency band.

Over one blade passage period, the UAV position, attitude, and rotor scattering coefficient vary slowly relative to the blade rotation.
If these quantities and $\Omega_i(t)$ are treated locally as constant, the $N_{\rm b}$ identical, uniformly spaced blades make $\psi_i(t)$ periodic with period $1/f_i(t)$, where $f_i(t)$ is the BPF in \eqref{eq:bpf}.
Restoring the slow variation makes this periodicity approximate.
The spectrum of $\psi_i(t)$ may therefore contain the BPF and its harmonics.

Let $\tau_{\max}$ denote the maximum round-trip delay of the UAV return.
Let $\nu_{\max}$ denote its maximum absolute Doppler shift, including blade micro-Doppler, over the considered UAV motion and rotor speed range.
We choose OFDM parameters such that $\tau_{\max}<T_{\rm cp}$ and $\nu_{\max}/\Delta f\leq\varepsilon_\nu$, where $\varepsilon_\nu$ is a prescribed small threshold.
The delay condition prevents intersymbol interference.
The Doppler condition makes intercarrier interference (ICI) negligible, so the frequency-domain response is approximately diagonal \cite{Sturm2009OFDM,shao2021federated,Wei2025RotorISAC}.

Let $t_n=nT_{\rm s}+T_{\rm cp}+T_{\rm u}/2$ be the center of the useful interval of symbol $n$.
Define the total frequency-domain response as
\begin{equation}
    H_{n,ap}[k]
=
H_{{\rm b},ap}(f_k,t_n)
+
\sum_{i=1}^{N}H_{i,ap}(f_k,t_n).
\end{equation}
Under the preceding conditions, downconversion, sampling, CP removal, and fast Fourier transform (FFT) processing at receive element $a$ yield $Y_{n,a}[k]=X_n[k]H_{n,ap_n}[k]+V_{n,a}[k]$, where $V_{n,a}[k]$ is receiver noise.
Since $X_n[k]\neq0$, the BS forms $\widehat H_{n,a}[k]=Y_{n,a}[k]/X_n[k]$.

MIMO-OFDM range and angle processing provides an estimate of the UAV center \cite{DiSerio2020PlanarMIMO,Hua2024SphericalMIMO}.
Denote the tracked center position by $\widehat{\bm p}(t)$.
The BS uses this center estimate for delay and translational Doppler compensation.
The instantaneous attitude $\bm Q(t)$ and individual rotor geometry remain embedded in the compensated rotor responses and are absorbed into the local complex coefficients used for BPF estimation.

Let $D_0(t)=\|\bm p(t)-\bar{\bm p}_{\rm T}\|_2+\|\bar{\bm p}_{\rm R}-\bm p(t)\|_2$ denote the reference propagation distance through the UAV center.
The corresponding translational Doppler is $\nu_0(t)=-f_{\rm c}\dot D_0(t)/c_0$.
Denote the tracked center distance and translational Doppler by $\widehat D_{0,n}$ and $\widehat\nu_{0,n}$, respectively.
The accumulated translational phase relative to the first OFDM symbol is $\widehat\varphi_n=2\pi T_{\rm s}\sum_{r=0}^{n-1}\widehat\nu_{0,r}$ for $n\geq1$, with $\widehat\varphi_0=0$.

The BS compensates the center delay and translational phase according to
\begin{equation}
\widetilde H_{n,a}[k]
=
\widehat H_{n,a}[k]
e^{\jmath2\pi k\Delta f\widehat D_{0,n}/c_0}
e^{-\jmath\widehat\varphi_n}.
\label{eq:compensated_mimo_observation}
\end{equation}
The first exponential removes the phase variation across subcarriers associated with the UAV center distance.
The second removes the accumulated phase due to translational Doppler.
The compensated observations retain the relative rotor center paths, body response, and blade modulation across all receive elements and subcarriers.
They form the input to the receiver in Sec.~\ref{sec:receiver}.

\section{Control Nullspace of Regular Even Multirotors}
\label{sec:nullspace}

For a prescribed control command $\bm w(t)$, let $\bm u_0(t)$ be a rotor allocation satisfying $\bm B\bm u_0(t)=\bm w(t)$.
We embed communication through an additional input variation $\Delta\bm u(t)$, so that $\bm u(t)=\bm u_0(t)+\Delta\bm u(t)$.
This variation preserves the control command exactly when $\bm B\Delta\bm u(t)=\bm0$ and must therefore lie in $\ker(\bm B)$.
The squared BPFs, however, depend on the total input $\bm u(t)$ and contain both the allocation required for control and the variation introduced for communication.
This nullspace condition applies to a general redundant allocation matrix.
We next characterize the available input variations for the regular even configuration and connect them to the squared BPF quantities used for message detection.
The time argument is omitted below for clarity.

For the regular even configuration introduced in Sec.~\ref{subsec:multirotor_model}, write $N=2N_{\rm p}$.
The rotor positions are $\bm r_i=L\allowbreak[\cos\vartheta_i,\allowbreak\sin\vartheta_i,\allowbreak 0]^{\mathsf T}$, where $\vartheta_i=2\pi(i-1)/N$ and $L>0$ is the common arm length.
With the rotors indexed in angular order, the alternating reaction torque signs are $\sigma_i=(-1)^{i-1}$.
The allocation matrix in \eqref{eq:allocation_matrix} becomes
\begin{equation}
\bm B_N=
\left[
\left(k_{\rm f},\,k_{\rm f}L\sin\vartheta_i,\,
-k_{\rm f}L\cos\vartheta_i,\,k_{\rm m}\sigma_i\right)^{\mathsf T}
\right]_{i=1}^{N}.
\label{eq:regular_allocation}
\end{equation}
For every even $N\geq4$, the four rows in \eqref{eq:regular_allocation} are mutually orthogonal and nonzero.
Hence, $\rank(\bm B_N)=4$ and $\dim\ker(\bm B_N)=N-4$.
The \hyperref[app:regular_allocation_rank]{supplementary proof} verifies the row orthogonality.

\subsection{Opposite Pair Coordinates}
\label{subsec:opposite_pair_representation}

Since $\vartheta_{c+N_{\rm p}}=\vartheta_c+\pi$, the two rotors in each diametrically opposite pair have opposite moment arms.
Equal input changes within the pair therefore cancel their roll and pitch contributions, while equal and opposite changes cancel their thrust contribution.
These two patterns suggest separating a general input variation into a part shared by the paired rotors and a part exchanged between them.
Their yaw effects depend on the rotor rotation directions and are considered below.

For $c=1,\ldots,N_{\rm p}$, the $c$th pair consists of rotors $c$ and $c+N_{\rm p}$.
Define its pair average and pair difference coordinates as
\[
\delta_{+,c}
=
\frac{\Delta u_c+\Delta u_{c+N_{\rm p}}}{2},
\qquad
\delta_{-,c}
=
\frac{\Delta u_c-\Delta u_{c+N_{\rm p}}}{2}.
\]
The inverse relations are $\Delta u_c=\delta_{+,c}+\delta_{-,c}$ and $\Delta u_{c+N_{\rm p}}=\delta_{+,c}-\delta_{-,c}$.
Let $\bm\delta_{+}$ and $\bm\delta_{-}$ stack the corresponding coordinates over all $N_{\rm p}$ pairs.
Every input variation $\Delta\bm u\in\R^{2N_{\rm p}}$ then has the unique representation
\begin{equation}
\Delta\bm u
=
\bm R_{+}\bm\delta_{+}
+
\bm R_{-}\bm\delta_{-},
\label{eq:pair_representation}
\end{equation}
where $\bm R_{\pm}=[\bm I_{N_{\rm p}},\,\pm\bm I_{N_{\rm p}}]^{\mathsf T}$.
In pair $c$, the component $\bm R_{+}\bm\delta_{+}$ changes both rotor inputs by $\delta_{+,c}$, whereas $\bm R_{-}\bm\delta_{-}$ changes them by $\delta_{-,c}$ and $-\delta_{-,c}$.

We next examine how the two components enter the control command.
The opposite angle relation above and the alternating reaction torque signs give $\sigma_{c+N_{\rm p}}=(-1)^{N_{\rm p}}\sigma_c$.
Let $\bm\sigma=(\sigma_c)_{c=1}^{N_{\rm p}}$, $\bm h_{\rm s}=(\sin\vartheta_c)_{c=1}^{N_{\rm p}}$, and $\bm h_{\rm c}=(\cos\vartheta_c)_{c=1}^{N_{\rm p}}$.
Applying \eqref{eq:regular_allocation} to the two components in \eqref{eq:pair_representation} gives
\begin{align}
\bm B_N\bm R_{+}\bm\delta_{+}
&=\bigl[2k_{\rm f}\bm1^{\mathsf T}\bm\delta_{+},\,0,\,0,\notag\\
&\qquad k_{\rm m}[1+(-1)^{N_{\rm p}}]\bm\sigma^{\mathsf T}\bm\delta_{+}\bigr]^{\mathsf T},
\label{eq:pair_same_control}\\
\bm B_N\bm R_{-}\bm\delta_{-}
&=\bigl[0,\,2k_{\rm f}L\bm h_{\rm s}^{\mathsf T}\bm\delta_{-},\,-2k_{\rm f}L\bm h_{\rm c}^{\mathsf T}\bm\delta_{-},\notag\\
&\qquad k_{\rm m}[1-(-1)^{N_{\rm p}}]\bm\sigma^{\mathsf T}\bm\delta_{-}\bigr]^{\mathsf T}.
\label{eq:pair_opposite_control}
\end{align}
The locations of the potentially nonzero entries in these two vectors show that the pair components affect disjoint control quantities, as stated next.

\begin{proposition}[Control Effects of Opposite Pair Coordinates]
\label{prop:pair_control_separation}
For a regular even multirotor, $\bm R_{+}\bm\delta_{+}$ and $\bm R_{-}\bm\delta_{-}$ contribute to disjoint control quantities.

\emph{1) $N\equiv2\pmod4$:}
The component $\bm R_{+}\bm\delta_{+}$ can affect only $F$, whereas $\bm R_{-}\bm\delta_{-}$ can affect only $M_x$, $M_y$, and $M_z$.

\emph{2) $N\equiv0\pmod4$:}
The component $\bm R_{+}\bm\delta_{+}$ can affect only $F$ and $M_z$, whereas $\bm R_{-}\bm\delta_{-}$ can affect only $M_x$ and $M_y$.
\end{proposition}
The \hyperref[app:pair_control_separation]{proof} is given in the supplementary material.

\subsection{Nullspace Decomposition}
\label{subsec:nullspace_decomposition}

We now impose the nullspace condition on the pair representation in \eqref{eq:pair_representation}.
Proposition~\ref{prop:pair_control_separation} shows that the pair average and pair difference components affect disjoint control quantities.
Therefore, $\bm B_N\Delta\bm u=\bm0$ if and only if $\bm B_N\bm R_{+}\bm\delta_{+}=\bm0$ and $\bm B_N\bm R_{-}\bm\delta_{-}=\bm0$.
The admissible pair average and pair difference coordinates can be characterized separately.

For the pair average coordinate, if $N\equiv2\pmod4$, only the thrust entry in \eqref{eq:pair_same_control} can be nonzero, so $\bm B_N\bm R_{+}\bm\delta_{+}=\bm0$ requires $\bm1^{\mathsf T}\bm\delta_{+}=0$.
If $N\equiv0\pmod4$, the yaw entry can also be nonzero, adding $\bm\sigma^{\mathsf T}\bm\delta_{+}=0$.
The admissible pair average coordinates form the subspace
\begin{equation}
\mathcal S_N
=
\begin{cases}
\operatorname{span}(\bm1)^{\perp},
&N\equiv2\pmod4,\\[1mm]
\operatorname{span}(\bm1,\bm\sigma)^{\perp},
&N\equiv0\pmod4.
\end{cases}
\label{eq:communication_subspace}
\end{equation}
Here, $\operatorname{span}(\cdot)$ denotes the linear span of its vector arguments, and $(\cdot)^\perp$ denotes the orthogonal complement of a subspace.
By construction, $\bm\delta_{+}\in\mathcal S_N$ if and only if $\bm B_N\bm R_{+}\bm\delta_{+}=\bm0$.
The subspace $\mathcal S_N$ therefore specifies which pair average coordinates preserve the control command.

For the pair difference coordinate, Equation~\eqref{eq:pair_opposite_control} shows that the roll and pitch contributions vanish when $\bm h_{\rm s}^{\mathsf T}\bm\delta_{-}=0$ and $\bm h_{\rm c}^{\mathsf T}\bm\delta_{-}=0$.
When $N\equiv2\pmod4$, canceling the yaw contribution additionally requires $\bm\sigma^{\mathsf T}\bm\delta_{-}=0$.
The admissible pair difference coordinates form the subspace
\begin{equation}
\mathcal D_N
=
\begin{cases}
\operatorname{span}(\bm h_{\rm s},\bm h_{\rm c},\bm\sigma)^{\perp},
&N\equiv2\pmod4,\\[1mm]
\operatorname{span}(\bm h_{\rm s},\bm h_{\rm c})^{\perp},
&N\equiv0\pmod4.
\end{cases}
\label{eq:difference_subspace}
\end{equation}
By construction, $\bm\delta_{-}\in\mathcal D_N$ if and only if $\bm B_N\bm R_{-}\bm\delta_{-}=\bm0$.
The subspace $\mathcal D_N$ therefore specifies which pair difference coordinates preserve the control command.

The subspaces $\mathcal S_N$ and $\mathcal D_N$ characterize the pair components that individually preserve the control command.
It remains to show that these components together span $\ker(\bm B_N)$ and to determine how many nullspace directions each contributes.

\begin{theorem}[Control Nullspace Decomposition]
\label{thm:nullspace_decomposition}
For every regular even configuration with $N\geq4$,
\begin{equation}
\ker(\bm B_N)
=
\bm R_{+}\mathcal S_N
\oplus
\bm R_{-}\mathcal D_N,
\label{eq:nullspace_decomposition}
\end{equation}
where $\oplus$ denotes a direct sum, and the two subspaces on the right side are orthogonal.
The notation $\bm R_{+}\mathcal S_N$ denotes $\{\bm R_{+}\bm s:\bm s\in\mathcal S_N\}$, with the analogous meaning for $\bm R_{-}\mathcal D_N$.
Their dimensions are determined by
\[
\begin{gathered}
(\dim\mathcal S_N,\dim\mathcal D_N)\\[-1mm]
=\begin{cases}
(N_{\rm p}-1,N_{\rm p}-3),&N\equiv2\pmod4,\\
(N_{\rm p}-2,N_{\rm p}-2),&N\equiv0\pmod4.
\end{cases}
\end{gathered}
\]
\end{theorem}

The \hyperref[app:nullspace_decomposition]{proof} is given in the supplementary material.
The decomposition in \eqref{eq:nullspace_decomposition} gives an explicit structure for the complete control nullspace in coordinates tied directly to opposite rotor pairs.
Every nullspace variation has a unique pair average coordinate in $\mathcal S_N$ and a pair difference coordinate in $\mathcal D_N$.
Their dimensions show how the $N-4$ nullspace degrees of freedom are divided between the two coordinates.
For the first five regular even configurations,
\[
\begin{array}{c|ccccc}
N&4&6&8&10&12\\ \hline
\dim\mathcal S_N&0&2&2&4&4\\
\dim\mathcal D_N&0&0&2&2&4\\
\dim\ker(\bm B_N)&0&2&4&6&8.
\end{array}
\]

For $N=4$, both $\mathcal S_4$ and $\mathcal D_4$ are trivial, so no control redundancy is available.
For $N=6$, $\dim\mathcal S_6=2$ and $\mathcal D_6=\{\bm0\}$, so its two nullspace degrees of freedom are represented solely by pair averages.
For every even $N\geq8$, both $\mathcal S_N$ and $\mathcal D_N$ are nontrivial, and the nullspace freedom is distributed between pair average and pair difference coordinates.
Thus, $N=6$ is the smallest regular even configuration with a nonzero control nullspace and no pair difference nullspace component.

\subsection{Rotor Input Parameterization}
\label{subsec:communication_coordinates}

The decomposition above identifies the pair coordinates of every control-preserving variation.
We now choose orthonormal coordinates within these subspaces and construct the corresponding nullspace mapping.
Let $\bm Z_{S,N}$ and $\bm Z_{D,N}$ have orthonormal columns spanning $\mathcal S_N$ and $\mathcal D_N$, respectively.
Write $\bm\delta_{+}=\bm Z_{S,N}\bm q_S$ and $\bm\delta_{-}=\bm Z_{D,N}\bm q_D$, where $\bm q_S\in\R^{\dim\mathcal S_N}$ and $\bm q_D\in\R^{\dim\mathcal D_N}$.
Stacking the two coordinates gives $\bm q=[\bm q_S^{\mathsf T},\bm q_D^{\mathsf T}]^{\mathsf T}\in\R^{N-4}$.
If one of the two subspaces is trivial, its block is absent.
The choice of orthonormal bases only fixes the coordinate axes within the two subspaces.
Any other orthonormal bases produce an orthogonal change of variables in $\bm q$ and represent the same physical nullspace variations.
Define the nullspace mapping
\begin{equation}
\bm T_N=
\begin{bmatrix}
\bm R_{+}\bm Z_{S,N} & \bm R_{-}\bm Z_{D,N}
\end{bmatrix}.
\label{eq:communication_mapping}
\end{equation}
Then every communication variation is uniquely represented as $\Delta\bm u=\bm T_N\bm q$, and every column of $\bm T_N$ lies in $\ker(\bm B_N)$.
Since $\bm R_{+}^{\mathsf T}\bm R_{+}=\bm R_{-}^{\mathsf T}\bm R_{-}=2\bm I$, $\bm R_{+}^{\mathsf T}\bm R_{-}=\bm0$, and both $\bm Z_{S,N}$ and $\bm Z_{D,N}$ have orthonormal columns, the mapping satisfies $\bm T_N^{\mathsf T}\bm T_N=2\bm I_{N-4}$.

The mapping above gives an explicit parameterization of the homogeneous input variation used for communication.
The BS, however, senses BPFs determined by the complete rotor input.
Since the control command $\bm w(t)$ is not assumed to be available at the BS, the receiver cannot directly determine the corresponding rotor allocation.
The UAV and the BS must therefore share the prescribed rule that maps a candidate control command to its rotor allocation.
We adopt the Euclidean minimum-norm allocation, a standard choice in control allocation \cite{Johansen2013ControlAllocation,Ducard2011MultirotorAllocation}.
Here, $\bm B_N^\dagger$ denotes the Moore--Penrose pseudoinverse of $\bm B_N$.
The complete rotor input is
\begin{equation}
\bm u
=
\bm B_N^{\dagger}\bm w+\bm T_N\bm q.
\label{eq:communication_rotor_inputs}
\end{equation}
For the full row rank matrix $\bm B_N$, $\bm B_N^{\dagger}\bm w$ is the unique minimum-norm particular solution and belongs to $\operatorname{range}(\bm B_N^{\mathsf T})=\ker(\bm B_N)^\perp$, whereas $\bm T_N\bm q$ is the homogeneous component in $\ker(\bm B_N)$.
The minimum-norm rule therefore assigns no nullspace component to the control allocation, leaving the complete nullspace freedom to the communication coordinate $\bm q$.
The two terms in \eqref{eq:communication_rotor_inputs} are thus the particular control solution and the homogeneous communication solution, and their orthogonality gives $\bm T_N^{\mathsf T}\bm B_N^\dagger=\bm0$.

\section{Nullspace Communication}
\label{sec:codebook}

The control nullspace identifies rotor input variations that preserve the instantaneous control command.
Turning these variations into communication symbols introduces a temporal challenge.
Messages are discrete, but rotor inputs must evolve continuously as the UAV executes its control task and switches between message states.
Moreover, even when a communication coordinate is held fixed, the rotor BPFs may vary with the control command, while the BS requires finite observation time to resolve their periodicity.
These requirements call for a communication scheme that accommodates continuous control, message transitions, and finite-duration sensing.

\begin{figure}[t]
\centering
\includegraphics[width=0.98\linewidth]{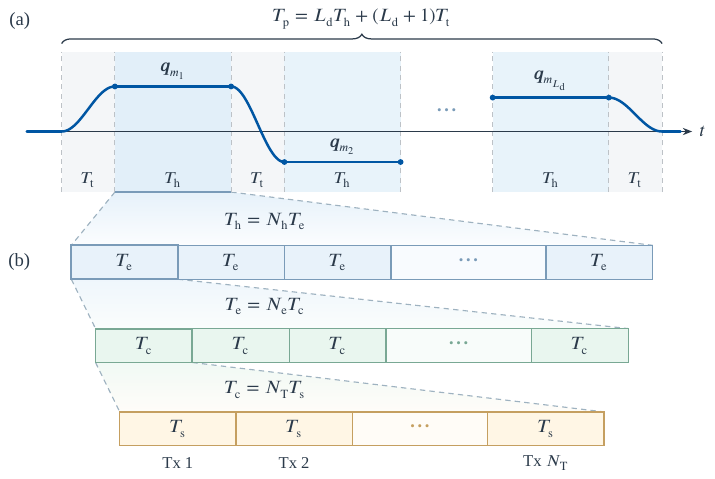}
\caption{Packet timing structure. (a) A packet starts and ends at the reference point $\bm q=\bm0$. Data codewords are held for $T_{\rm h}$ and successive coordinate values are connected by transitions of duration $T_{\rm t}$. (b) Each holding interval contains $N_{\rm h}$ BPF estimation intervals of duration $T_{\rm e}$, each comprising $N_{\rm e}$ complete TDM cycles with $N_{\rm T}$ OFDM symbols per cycle.}
\label{fig:packet_timing}
\end{figure}

\subsection{Message Encoding}
\label{subsec:codebook_construction}

For an alphabet size $J\geq2$, define the codebook as $\mathcal C_J=\{\bm q_1,\ldots,\bm q_J\}\subset\R^{N-4}$, with $\bm q_m\neq\bm q_{m'}$ for $m\neq m'$.
During a holding interval carrying message $m$, the rotor input is $\bm u(t)=\bm B_N^{\dagger}\bm w(t)+\bm T_N\bm q_m$.
The control command $\bm w(t)$ may vary continuously within the interval, whereas the codeword $\bm q_m$ remains fixed.
Since $\bm B_N\bm T_N=\bm0$, every codeword preserves the instantaneous control command generated by the minimum-norm allocation.

To characterize the unknown control command at the receiver and the physical constraints on each codeword, we use the following common admissible set.

\begin{definition}[Admissible Control Commands]
\label{def:admissible_commands}
Let $\mathcal E\subset\R^4\times\R^4$ be a nonempty compact set of admissible command-rate pairs $(\bm w,\dot{\bm w})$, where $\dot{\bm w}(t)=\mathrm d\bm w(t)/\mathrm dt=[\dot F(t),\dot M_x(t),\dot M_y(t),\dot M_z(t)]^{\mathsf T}$ denotes the rates of change of the commanded thrust and body torques.
The associated set of admissible instantaneous control commands is $\mathcal W_{\mathcal E}\triangleq\{\bm w:\exists\,\dot{\bm w}\ \text{with}\ (\bm w,\dot{\bm w})\in\mathcal E\}$.
\end{definition}

The set $\mathcal W_{\mathcal E}$ is nonempty and compact.
It specifies the unknown instantaneous command in message detection, while $\mathcal E$ also retains the command rates needed for rotor input feasibility.

\subsection{Packet Structure}
\label{subsec:packet_construction}

A single codeword must be observed over a sufficiently long duration to accumulate reliable evidence for message detection.
However, the associated rotor BPFs cannot in general be treated as constant over that entire duration.
This creates two distinct time scales: a holding interval over which one codeword is maintained, and shorter BPF estimation intervals over which the BPFs are locally approximated as constant.
Finite-duration transitions are further inserted between successive codewords to respect the rotor input dynamics.
Fig.~\ref{fig:packet_timing} illustrates the resulting packet timing structure.

Choose positive integers $N_{\rm e}$ and $N_{\rm h}$ and define
\[
T_{\rm e}=N_{\rm e}T_{\rm c},
\qquad
T_{\rm h}=N_{\rm h}T_{\rm e}.
\]
Each holding interval is partitioned into $N_{\rm h}$ contiguous BPF estimation intervals, each comprising $N_{\rm e}$ complete TDM cycles.
The codeword $\bm q_m$ remains fixed throughout the holding interval, whereas $\bm w(t)$ and the corresponding rotor BPFs may evolve continuously.
Within each interval of duration $T_{\rm e}$, the BPFs are approximated by their midpoint values to obtain a local BPF set estimate.
The resulting compatibility costs from all $N_{\rm h}$ intervals are combined for one message decision.

Rotor input rate limits require finite-duration transitions between successive codewords.
We choose the transition duration $T_{\rm t}$ as an integer multiple of $T_{\rm c}$, so that every holding and transition boundary aligns with a complete TDM cycle.
During each transition, $\bm q(t)$ moves continuously along the line segment between successive coordinate values.
Since $\bm B_N\bm T_N=\bm0$, the rotor input variation $\bm T_N\bm q(t)$ remains in $\ker(\bm B_N)$ at every instant, preserving $\bm B_N\bm u(t)=\bm w(t)$ throughout the transition.

A packet starts from the reference point $\bm q=\bm0$, visits $L_{\rm d}$ codewords selected from $\mathcal C_J$, and finally returns to $\bm0$.
Thus, the reference point marks the packet boundaries and the endpoints of the initial and final transitions.
There are $L_{\rm d}$ holding intervals and $L_{\rm d}+1$ transitions, giving the packet duration
\[
T_{\rm p}=L_{\rm d}T_{\rm h}+(L_{\rm d}+1)T_{\rm t}.
\]
With packet timing established, the BS excludes the transition intervals from BPF estimation.
Each holding interval carries one of $J$ messages, giving the effective communication rate $R_{\rm eff}=L_{\rm d}\log_2J/T_{\rm p}$ bit/s.

\begin{remark}[Comparison with Position Modulation]
Existing embodied position modulation formulations encode messages by selecting controllable scatterer positions and characterize communication after each selected position has been established~\cite{Shao2026Embodied,Lei2026NearFieldEmbodied}.
Hence, the motion between successive codewords is not included in the communication duration.
Here, codeword switching is incorporated into the packet timing under the rotor input rate limits, while the intermediate variations remain in the control nullspace.
Accordingly, $T_{\rm p}$ and $R_{\rm eff}$ account for both codeword observation and switching.
\end{remark}

\section{Receiver Design}
\label{sec:receiver}

The BS decodes each transmitted message from the compensated MIMO-OFDM echoes in \eqref{eq:compensated_mimo_observation}.
The nullspace structure in Sec.~\ref{sec:nullspace} provides a simple reference for this task.
If the squared BPFs were associated with their rotor indices and stacked as \(\bm g=[f_1^2,\ldots,f_N^2]^{\mathsf T}\), the communication coordinate could be recovered directly as \(\bm q=(2\kappa^2)^{-1}\bm T_N^{\mathsf T}\bm g\), with the contribution of the unknown control command removed by the minimum-norm allocation structure.

In practice, however, the compensated echo does not provide this indexed BPF vector.
The blade responses of all rotors and their harmonics are superimposed in the temporal observations, so the receiver must infer the BPF values from their periodicity.
Coincident BPFs appear as a single value, and the resulting observation is an unlabeled set of distinct BPFs without rotor association or multiplicity information.
The direct recovery above is therefore unavailable at the BS.

\begin{figure}[t]
\centering
\includegraphics[width=0.98\columnwidth]{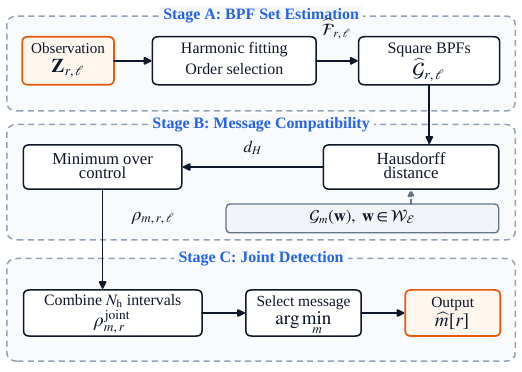}
\caption{Receiver processing flow for holding interval $r$. Local harmonic fitting estimates distinct BPF sets from the compensated MIMO-OFDM observations. Each squared BPF set is compared with the candidate sets generated by message $m$ over admissible control commands. Compatibility costs are combined across the $N_{\rm h}$ estimation intervals for one message decision.}
\label{fig:receiver_flow}
\end{figure}

We therefore adopt a control-profiled set-matching (CPSM) receiver that operates directly on unlabeled BPF sets.
Each BPF estimation interval provides an estimate of the distinct BPF set.
Message detection then compares the corresponding squared BPF set with those generated by each candidate codeword over the admissible command set \(\mathcal W_{\mathcal E}\).
Since the codeword remains fixed throughout a holding interval while the control command may vary, the compatibility information from its BPF estimation intervals is combined for one message decision.
 Fig.~\ref{fig:receiver_flow} summarizes the receiver processing flow.

\subsection{BPF Set Estimation}
\label{subsec:bpf_estimation}

The compensated samples $\widetilde H_{n,a}[k]$ in \eqref{eq:compensated_mimo_observation} retain the blade periodicity, with the body response, propagation, and attitude absorbed into unknown complex coefficients.
Consider holding interval $r\in\{1,\ldots,L_{\rm d}\}$ and let $\ell\in\{0,\ldots,N_{\rm h}-1\}$ index its BPF estimation intervals.
Within interval $\ell$, let $s=0,\ldots,N_{\rm e}-1$ index the complete TDM cycles.
For each cycle $s$, the compensated samples over its $N_{\rm T}$ transmit slots, all $N_{\rm R}$ receive elements, and all $N_{\rm c}$ active subcarriers are stacked as $\bm z_{r,\ell}[s]\triangleq\operatorname{vec}\!\big([\widetilde H_{n,a}[k]]_{\text{cycle }s}\big)\in\C^{N_{\rm T}N_{\rm R}N_{\rm c}}$.
The stacking order follows the transmit slot, receive element, and subcarrier indices consistently across cycles.
The $N_{\rm e}$ cycle vectors are then collected as $\bm Z_{r,\ell}=[\bm z_{r,\ell}[0],\ldots,\bm z_{r,\ell}[N_{\rm e}-1]]\in\C^{N_{\rm T}N_{\rm R}N_{\rm c}\times N_{\rm e}}$.
Each $\bm z_{r,\ell}[s]$ contains the MIMO and frequency observations of one TDM cycle, while their variation over $s$ contains the temporal periodicity used to estimate the distinct BPF values.

As established in Sec.~\ref{subsec:ofdm_model}, the blade modulation can contain the BPF and its integer harmonics.
Let $K\geq1$ be the maximum retained harmonic order and let every rotor BPF lie in the prescribed interval $[f_{\min},f_{\max}]$ with $0<f_{\min}<f_{\max}$.
We require $Kf_{\max}<1/(2T_{\rm c})$ so that all retained harmonics lie inside the slow time Nyquist interval.
For $K\geq2$, we further impose $f_{\max}<2f_{\min}$.
Since the second and higher harmonics start from $2f_{\min}$, this condition prevents them from overlapping with the BPF range.
Hence, any spectral line within the BPF range must correspond to a fundamental BPF.

Since the control command may vary during a holding interval, the rotor BPFs and their complex coefficients can also change over time.
To obtain a local harmonic representation, we approximate these quantities by their midpoint values within each BPF estimation interval.
Combining the contributions from rotors with identical midpoint BPFs gives
\begin{equation}
\begin{aligned}
\bm z_{r,\ell}[s]
={}&\bm c_{0,r,\ell}
+\sum_{j=1}^{R_{r,\ell}}
\sum_{\substack{h=-K\\h\neq0}}^{K}
\bm c_{j,h,r,\ell}
 e^{\jmath2\pi h\widetilde f_{j,r,\ell}sT_{\rm c}}\\
&+\bm e_{r,\ell}[s],
\qquad s=0,\ldots,N_{\rm e}-1.
\end{aligned}
\label{eq:aggregate_bpf_model}
\end{equation}
where $\widetilde f_{1,r,\ell},\ldots,\widetilde f_{R_{r,\ell},r,\ell}$ are the distinct midpoint BPF values and $R_{r,\ell}\leq N$.
The vector $\bm c_{0,r,\ell}$ collects the locally constant component.
Each $\bm c_{j,h,r,\ell}$ is an unknown aggregate coefficient vector that absorbs the array response, scattering coefficients, TDM slot phase offsets, and attitude dependent terms associated with harmonic $h$ of BPF $\widetilde f_{j,r,\ell}$.
If several rotors have the same midpoint BPF, their contributions are combined in the corresponding coefficient vectors.
The residual $\bm e_{r,\ell}[s]$ collects receiver noise, unretained higher harmonics and their sampling aliases, variation of the local coefficients, and departure from the locally constant BPF approximation.

\begin{proposition}[BPF Set Identifiability]
\label{prop:bpf_set_identifiability}
Consider the exact locally constant finite harmonic model in \eqref{eq:aggregate_bpf_model}, i.e., $\bm e_{r,\ell}[s]=\bm0$.
Suppose the frequency conditions above hold and every distinct BPF has a nonzero aggregate fundamental coefficient vector.
If $N_{\rm e}\geq4KN+1$, then the unordered set of distinct BPF values is uniquely determined among all admissible models with at most $N$ distinct BPFs.
If the distinct order $R$ is known and the candidate models are restricted to order $R$, $N_{\rm e}\geq4KR+1$ is sufficient.
\end{proposition}

The \hyperref[supp:subsec:bpf_identifiability_proof]{proof} is given in the supplementary material.
The distinct BPF set remains identifiable from finite aggregate observations even when several rotors share a BPF and the number of distinct BPFs is unknown.
The uniform sample threshold is worst-case tight under the adopted free complex coefficient model and gives a sufficient local observation duration $T_{\rm e}=N_{\rm e}T_{\rm c}$.

The unknown complex harmonic coefficients in \eqref{eq:aggregate_bpf_model} enter linearly, whereas the distinct BPF values enter through temporal exponentials.
For each candidate number $R\in\{1,\ldots,N\}$ of distinct BPFs, we eliminate the coefficients by variable projection \cite{Golub1973VariableProjection} and fit the $R$ frequencies.
Since exact BPF coincidences change the number of distinct components, a Bayesian information criterion (BIC) penalized fit \cite{Schwarz1978BIC} selects the order $\widehat R_{r,\ell}$ under noisy observations.
In the exact noiseless model, the smallest admissible order giving an exact fit is selected.
The selected frequencies $\widehat{\bm f}_{\widehat R_{r,\ell},r,\ell}$ define the estimated BPF set; the fitting objective, model-order criterion, and frequency-search implementation are detailed in Supplementary Section~\ref{supp:subsec:local_bpf_estimator}.
The identifiability result above applies to the exact local model, while subsequent message detection uses these estimated sets under receiver noise and local modeling error.

Let the estimated distinct BPF set in interval $(r,\ell)$ be
\[
\widehat{\mathcal F}_{r,\ell}
=
\{\widehat f_{1,r,\ell},\ldots,\widehat f_{\widehat R_{r,\ell},r,\ell}\}.
\]
The communication model is linear in the squared BPF because $f_i^2(t)=\kappa^2u_i(t)$.
The detector therefore uses the unlabeled distinct squared BPF set
\[
\widehat{\mathcal G}_{r,\ell}
\triangleq
\{\widehat f^{\,2}:\widehat f\in\widehat{\mathcal F}_{r,\ell}\}.
\]
Each BPF estimation interval is represented by its distinct BPF set.
Crossing, exact overlap, and later separation are expressed directly through changes in the set values and cardinality, and the common message index links all estimation intervals in the holding interval.

\subsection{Message Detection}
\label{subsec:message_detection}

The regular allocation matrix $\bm B_N$ in \eqref{eq:regular_allocation} is determined by the fixed body frame rotor geometry, rotor rotation signs, and propulsion coefficients in the adopted multirotor model \cite{Ducard2011MultirotorAllocation,Johansen2013ControlAllocation}.
We assume its calibrated value, and hence the minimum-norm allocation map $\bm B_N^\dagger$, is available to the BS.
The instantaneous control command remains unknown.
Using the admissible command set $\mathcal W_{\mathcal E}$ defined in Sec.~\ref{subsec:codebook_construction}, the receiver tests each candidate message over all admissible control commands.

If message $m$ is held and the instantaneous control command is $\bm w$, the physical squared BPF set is
\[
\mathcal G_m(\bm w)
\triangleq
\left\{
\kappa^2\left(
[\bm B_N^\dagger\bm w]_i+[\bm T_N\bm q_m]_i
\right):i=1,\ldots,N
\right\}.
\]
The braces denote an ordinary finite set, so repeated values are merged.
This matches the output of the temporal BPF estimator when several rotors have the same BPF.

For finite nonempty sets $\mathcal A,\mathcal B\subset\R$, their Hausdorff distance is defined as \cite{Burago2001MetricGeometry}
\[
d_H(\mathcal A,\mathcal B)
=
\max\left\{
\sup_{a\in\mathcal A}\inf_{b\in\mathcal B}|a-b|,
\sup_{b\in\mathcal B}\inf_{a\in\mathcal A}|b-a|
\right\}.
\]
For candidate message $m$, the compatibility cost in interval $(r,\ell)$ is
\begin{equation}
\rho_{m,r,\ell}
\triangleq
\inf_{\bm w\in\mathcal W_{\mathcal E}}
d_H\!\left(
\widehat{\mathcal G}_{r,\ell},
\mathcal G_m(\bm w)
\right).
\label{eq:local_message_compatibility}
\end{equation}
For each BPF estimation interval, the compatibility cost minimizes over $\mathcal W_{\mathcal E}$ to account for the unknown midpoint control command in the local model.
The control command $\bm w(t)$ remains continuous, while the message index is shared across the $N_{\rm h}$ estimation intervals.
We therefore combine the local costs as
\begin{equation}
\rho_{m,r}^{\rm joint}
\triangleq
\left(
\frac{1}{N_{\rm h}}
\sum_{\ell=0}^{N_{\rm h}-1}
\rho_{m,r,\ell}^2
\right)^{1/2},
\qquad
\widehat m[r]
=
\underset{1\leq m\leq J}{\arg\min}\ \rho_{m,r}^{\rm joint}.
\label{eq:message_detector}
\end{equation}
The complete holding duration therefore contributes to one message decision, while each interval is evaluated using its locally estimated BPF set and unknown midpoint control command.

The compatibility test can be implemented without discretizing the unknown control command.
Since $\rank(\bm B_N^\dagger)=4$, four suitably selected rotor indices determine a control candidate from four observed squared BPF values.
For a noiseless observed set containing $R$ distinct values, at most $R^4$ candidates need to be checked against $\mathcal W_{\mathcal E}$ and the complete generated set.
This construction also permits coincident BPFs, as established in Supplementary Proposition~\ref{prop:four_anchor_compatibility}.
The opposite pair structure in Sec.~\ref{sec:nullspace} further reduces redundant communication coordinate assignments.
For $N=6$ with six distinct observed BPFs, the $6!$ rotor assignments yield at most $6!/2^3=90$ distinct communication coordinate assignments (Supplementary Section~\ref{supp:subsec:pair_structured_detection}).

For the noisy cost in \eqref{eq:local_message_compatibility}, if $\mathcal W_{\mathcal E}$ has a bounded polyhedral representation, the Hausdorff minimization can be evaluated exactly through finite disjunctive linear constraints that enforce coverage in both directions between the generated and observed values.
Equivalently, it can be solved by finite enumeration of linear programs (LPs) or a mixed-integer linear program (MILP) without discretizing the four-dimensional control space.
Supplementary Section~\ref{supp:subsec:finite_compatibility_opt} gives the finite formulation.

\subsection{Detection Robustness}
\label{subsec:error_analysis}

The relevant codebook separation is the minimum distance between the sets that two different messages can generate under any admissible control commands.
Define
\begin{equation}
D_{\mathcal E}(\mathcal C_J)
\triangleq
\min_{m\neq m'}
\ \inf_{\bm w,\bm w'\in\mathcal W_{\mathcal E}}
 d_H\!\left(
\mathcal G_m(\bm w),
\mathcal G_{m'}(\bm w')
\right).
\label{eq:observation_set_distance}
\end{equation}

\begin{proposition}[Robust Message Detection]
\label{prop:robust_set_detection}
Suppose holding interval \(r\) carries message \(m\).
Let \(\bm w_{r,\ell}\in\mathcal W_{\mathcal E}\) denote the actual control command at the midpoint of estimation interval \(\ell\).
Suppose the estimated set satisfies \(d_H(\widehat{\mathcal G}_{r,\ell},\mathcal G_m(\bm w_{r,\ell}))\leq\varepsilon_g\) for every \(\ell\).
If
\[
D_{\mathcal E}(\mathcal C_J)>2\varepsilon_g,
\]
then the joint detector in \eqref{eq:message_detector} uniquely returns \(m\).
\end{proposition}

The \hyperref[supp:subsec:robust_set_detection_proof]{proof} is given in the supplementary material.
Since $D_{\mathcal E}$ is minimized over the admissible command set, it provides the same message separation for every BPF estimation interval.
The joint cost in \eqref{eq:message_detector} combines these interval compatibility values across the holding interval.

If the BPF estimation error is specified in the BPF domain, let $\mathcal F_{r,\ell}$ be the true distinct BPF set and suppose $d_H(\widehat{\mathcal F}_{r,\ell},\mathcal F_{r,\ell})\leq\varepsilon_f$, with all true BPFs bounded by $f_{\max}$.
Squaring the nonnegative frequencies gives the interface $\varepsilon_g
\leq
(2f_{\max}+\varepsilon_f)\varepsilon_f$.
This connects the BPF estimation accuracy in each interval directly to the message separation in \eqref{eq:observation_set_distance}.

\section{Codebook Design}
\label{sec:analysis}

The admissible pairs in $\mathcal E$ determine which communication coordinates can be used while keeping every rotor inside its operating range.
Moving between such coordinates introduces an additional rotor input rate and therefore determines the required transition duration.
These physical constraints define the feasible codebooks, whose locations are then optimized using the observation separation $D_{\mathcal E}(\mathcal C_J)$ derived in Sec.~\ref{sec:receiver}.

For each admissible pair $\chi=(\bm w,\dot{\bm w})\in\mathcal E$, the minimum-norm allocation and its derivative are $\bm u_0(\chi)=\bm B_N^{\dagger}\bm w$ and $\dot{\bm u}_0(\chi)=\bm B_N^{\dagger}\dot{\bm w}$.
Their $i$th components are denoted by $u_{0,i}(\chi)$ and $\dot u_{0,i}(\chi)$, respectively.

The physical implementation imposes both magnitude and rate limits on each rotor input.
We require $u_{\min}\leq u_i(t)\leq u_{\max}$ with $0\leq u_{\min}<u_{\max}$, and
\begin{equation}
|\dot u_i(t)|\leq\dot u_{\max},\qquad i=1,\ldots,N,
\label{eq:input_rate_bound}
\end{equation}
where $\dot u_{\max}>0$ is the maximum admissible rotor input rate.
Together with the receiver operating range $f_i\in[f_{\min},f_{\max}]$, the magnitude constraint restricts each rotor to $u_{\rm lo}\leq u_i\leq u_{\rm hi}$, where $u_{\rm lo}\triangleq\max\{u_{\min},(f_{\min}/\kappa)^2\}$ and $u_{\rm hi}\triangleq\min\{u_{\max},(f_{\max}/\kappa)^2\}$.
We assume $u_{\rm lo}<u_{\rm hi}$.
The set $\mathcal E$ is chosen so that the minimum-norm allocation itself satisfies this interval and \eqref{eq:input_rate_bound} for every rotor, and we require $\chi(t)\in\mathcal E$ throughout the packet.

\subsection{Admissible Coordinate Region}
\label{subsec:admissible_region}

For each rotor, let $\underline u_{0,i}\triangleq\inf_{\chi\in\mathcal E}u_{0,i}(\chi)$ and $\overline u_{0,i}\triangleq\sup_{\chi\in\mathcal E}u_{0,i}(\chi)$.
A fixed communication coordinate $\bm q$ is admissible for all pairs in $\mathcal E$ when the corresponding rotor inputs remain in $[u_{\rm lo},u_{\rm hi}]$ for every $\chi\in\mathcal E$.
The admissible coordinate region is therefore
\begin{equation}
\begin{aligned}
\mathcal P_{\mathcal E}\triangleq\bigl\{\bm q\in\R^{N-4}:\;&u_{\rm lo}-\underline u_{0,i}\leq[\bm T_N\bm q]_i,\\
&[\bm T_N\bm q]_i\leq u_{\rm hi}-\overline u_{0,i},\quad i=1,\ldots,N\bigr\}.
\end{aligned}
\label{eq:admissible_nullspace_region}
\end{equation}
Because the minimum-norm allocation itself lies in $[u_{\rm lo},u_{\rm hi}]$, $\bm0\in\mathcal P_{\mathcal E}$.
The set is an intersection of linear slabs and is therefore convex.
Consequently, the line segment joining any two coordinates in $\mathcal P_{\mathcal E}$ remains in $\mathcal P_{\mathcal E}$.
A transition along this segment therefore satisfies the rotor input magnitude limits whenever its endpoints are admissible.

For $N=6$, the nullspace contains only the two pair average degrees of freedom.
In pair coordinates, \eqref{eq:admissible_nullspace_region} reduces to a polygon in the plane $\delta_{+,1}+\delta_{+,2}+\delta_{+,3}=0$.
If the three opposite pairs have a common symmetric margin $|\delta_{+,c}|\leq h$, this polygon is a regular hexagon.
This example illustrates directly how $\mathcal E$ limits the admissible coordinate region.

\subsection{Transition Requirement}
\label{subsec:transition_requirement}

A fixed communication coordinate introduces no additional rotor input rate during a holding interval because $\dot{\bm q}=\bm0$ and therefore $\dot{\bm u}(t)=\dot{\bm u}_0(t)$.
Additional rate is required only while moving between coordinate values.
For a transition from $\bm q_a$ to $\bm q_b$, let $\lambda\in[0,T_{\rm t}]$ be its local time.
We adopt the smooth interpolation
\begin{equation}
\bm q(\lambda)=\bm q_a+\eta(\lambda)(\bm q_b-\bm q_a),\qquad
\eta(\lambda)=\frac{1-\cos(\pi\lambda/T_{\rm t})}{2}.
\label{eq:half_cosine_transition}
\end{equation}
It remains on the line segment between the endpoints, has zero derivative at both endpoints, and satisfies $\bm B_N\bm T_N\bm q(\lambda)=\bm0$ throughout the transition.
Its derivative determines the additional rotor input rate.
Define the available positive and negative rate margins of rotor $i$ over $\mathcal E$ by
\begin{equation}
\begin{aligned}
r_i^+&\triangleq\dot u_{\max}-\sup_{\chi\in\mathcal E}\dot u_{0,i}(\chi),\\
r_i^-&\triangleq\dot u_{\max}+\inf_{\chi\in\mathcal E}\dot u_{0,i}(\chi).
\end{aligned}
\label{eq:input_rate_reserves}
\end{equation}
Both are nonnegative by the definition of $\mathcal E$.
For an ordered transition from $\bm q_a$ to $\bm q_b$, define $z_i(\bm q_a,\bm q_b)\triangleq[\bm T_N(\bm q_b-\bm q_a)]_i$.
For the half-cosine interpolation in \eqref{eq:half_cosine_transition}, the shortest continuous duration that protects the rotor input rate uniformly over $\mathcal E$ is
\begin{equation}
T^{\rm req}(\bm q_a,\bm q_b)
\triangleq
\frac{\pi}{2}\max_{1\leq i\leq N}
\begin{cases}
\dfrac{z_i(\bm q_a,\bm q_b)}{r_i^+},&z_i(\bm q_a,\bm q_b)>0,\\[2mm]
\dfrac{-z_i(\bm q_a,\bm q_b)}{r_i^-},&z_i(\bm q_a,\bm q_b)<0,\\[2mm]
0,&z_i(\bm q_a,\bm q_b)=0,
\end{cases}
\label{eq:ordered_transition_duration}
\end{equation}
where a positive numerator divided by a zero rate margin is interpreted as $+\infty$.

For a codebook $\mathcal C_J$, a packet can contain the ordered transitions $(\bm0,\bm q_m)$, $(\bm q_m,\bm q_{m'})$, and $(\bm q_m,\bm0)$ for $m,m'\in\{1,\ldots,J\}$ with $m\neq m'$.
Let $\mathcal T(\mathcal C_J)$ denote this set of ordered coordinate pairs and define
\[
T_{\rm req}(\mathcal C_J)
\triangleq
\max_{(\bm q_a,\bm q_b)\in\mathcal T(\mathcal C_J)}
T^{\rm req}(\bm q_a,\bm q_b).
\]
Since $0\leq\dot\eta(\lambda)\leq\pi/(2T_{\rm t})$, \eqref{eq:ordered_transition_duration} is exact for the adopted half-cosine path.
The implemented transition duration is chosen on the TDM grid specified in Sec.~\ref{subsec:packet_construction}, so $T_{\rm t}$ is an integer multiple of $T_{\rm c}$ satisfying $T_{\rm t}\geq T_{\rm req}(\mathcal C_J)$.

\begin{theorem}[Packet Realization]
\label{thm:packet_support}
Let $\mathcal C_J\subset\mathcal P_{\mathcal E}$ and $T_{\rm t}\geq T_{\rm req}(\mathcal C_J)$.
For every packet with $\chi(t)\in\mathcal E$ throughout its duration, all rotor inputs remain within the actuator and BPF operating ranges and satisfy \eqref{eq:input_rate_bound}.
\end{theorem}

The \hyperref[app:packet_support]{proof} is given in the supplementary material.
The theorem identifies the codebooks whose codewords and transitions can be realized within the prescribed packet timing.
Their locations inside this feasible region can then be chosen according to the observation separation $D_{\mathcal E}(\mathcal C_J)$ in \eqref{eq:observation_set_distance}.

\subsection{Codebook Optimization}
\label{subsec:supported_codebooks}

For a prescribed alphabet size $J$ and transition duration $T_{\rm t}$ for which at least one feasible $J$ point codebook exists, the codebook should maximize the separation between the BPF set observations while remaining physically realizable.
For later use, define its deterministic squared BPF error tolerance as $\varepsilon_{\rm tol}(\mathcal C_J)\triangleq D_{\mathcal E}(\mathcal C_J)/2$.
Proposition~\ref{prop:robust_set_detection} guarantees correct detection whenever $\varepsilon_g<\varepsilon_{\rm tol}(\mathcal C_J)$.
We therefore consider
\begin{equation}
\begin{aligned}
\mathcal C_J^\star\in\underset{\mathcal C_J}{\arg\max}\quad
&D_{\mathcal E}(\mathcal C_J)\\
\text{s.t.}\quad
&|\mathcal C_J|=J,\qquad \mathcal C_J\subset\mathcal P_{\mathcal E},\\
&T_{\rm req}(\mathcal C_J)\leq T_{\rm t}.
\end{aligned}
\label{eq:robust_codebook_design}
\end{equation}
The objective compares each pair of messages over the admissible command set $\mathcal W_{\mathcal E}$, and the constraints enforce the admissible coordinate region and the transition duration.
Maximizing $D_{\mathcal E}$ therefore maximizes $\varepsilon_{\rm tol}(\mathcal C_J)$ within the physical packet constraints.
A positive deterministic error tolerance additionally requires $D_{\mathcal E}(\mathcal C_J^\star)>0$.

We construct the codebook from a finite pool of candidate coordinates in $\mathcal P_{\mathcal E}$.
Pairwise transition feasibility and observation separation are evaluated using \eqref{eq:ordered_transition_duration} and \eqref{eq:observation_set_distance}, respectively.
A greedy search with multiple initializations selects $J$ coordinates, followed by feasible single-coordinate exchanges to improve the minimum separation.
For bounded polytopic $\mathcal W_{\mathcal E}$, the finite compatibility and distance problems admit MILP formulations, as detailed in Supplementary Sections~\ref{supp:subsec:finite_compatibility_opt} and~\ref{supp:subsec:pairwise_distance_opt}.
The procedure yields a feasible codebook with a computed minimum separation or its bound.

\paragraph{Computational Complexity}
The main computational cost of codebook construction comes from pairwise separation evaluations.
For $Q$ candidate coordinates, at most $Q(Q-1)/2$ separation problems are solved offline, and their results are reused during greedy selection and coordinate exchanges.
Online encoding only requires selecting the corresponding communication coordinate.

\section{Numerical Results}
\label{sec:numerical_results}

The control nullspace allows a UAV to change its rotor BPFs without changing the commanded total thrust and body torques.
Communication performance depends on whether these changes remain distinguishable in the aggregate echo when rotor identity and the instantaneous control command are unknown.
We examine the BPF signatures, the behavior of the set receiver, and the relation between physical transition time and detection reliability.

\begin{table}[!t]
\centering
\caption{Common numerical parameters.}
\label{tab:simulation_parameters}
\footnotesize
\renewcommand{\arraystretch}{1.07}
\begin{tabular}{lcc}
\toprule
Parameter & Symbol & Value \\
\midrule
Carrier frequency & $f_{\rm c}$ & $5.9$ GHz \\
Active subcarriers & $N_{\rm c}$ & $600$ \\
Subcarrier spacing & $\Delta f$ & $60$ kHz \\
Useful OFDM duration & $T_{\rm u}$ & $16.67~\mu$s \\
Cyclic prefix duration & $T_{\rm cp}$ & $8.33~\mu$s \\
OFDM symbol duration & $T_{\rm s}$ & $25~\mu$s \\
Transmit array & $N_{\rm T}$ & $4\;(2\times2)$ \\
Receive array & $N_{\rm R}$ & $144\;(12\times12)$ \\
TDM cycle duration & $T_{\rm c}$ & $100~\mu$s \\
Retained harmonic order & $K$ & $10$ \\
Cycles per local interval & $N_{\rm e}$ & $1000$ \\
Local interval duration & $T_{\rm e}$ & $100$ ms \\
Local intervals per holding & $N_{\rm h}$ & $5$ \\
Holding duration & $T_{\rm h}$ & $500$ ms \\
Reference BPF & $f_{\rm ref}$ & $120$ Hz \\
Reference transition duration & $T_{\rm t}$ & $1$ s \\
\bottomrule
\end{tabular}
\end{table}

Table~\ref{tab:simulation_parameters} summarizes the waveform, receiver, and timing parameters.
The UAV center is located $15$ m from the BS at azimuth $25^\circ$ and elevation $45^\circ$.
Adjacent rotor centers are separated by $0.35$ m, and each rotor carries two blades of length $0.10$ m.
The BS arrays have half-wavelength element spacing.
The reference rotor input is $u_{\rm ref}=(f_{\rm ref}/\kappa)^2$.
The rotor inputs lie in $[0.60,1.40]u_{\rm ref}$.
The minimum-norm allocation varies within $\pm0.02u_{\rm ref}$ around the reference input, with rate bounded by $0.03u_{\rm ref}\,{\rm s}^{-1}$, and the total rotor input rate limit is $0.80u_{\rm ref}\,{\rm s}^{-1}$.

The signal-to-noise ratio (SNR) is referenced to the aggregate periodic blade echo.
We use the nominal $N=6$ configuration at zero communication offset and normalize its phase-averaged periodic echo power to unity.
The rotor scattering amplitudes scale as $1/\sqrt{N}$.
For an SNR of $\gamma$ dB, the complex receiver noise variance is $\sigma_V^2=10^{-\gamma/10}$, held fixed across messages and channel realizations.
Hence, variations in the received echo caused by rotor motion, the control command, and array response remain reflected in the detection performance.

\subsection{Aggregate BPF Signatures}
\label{subsec:numerical_mechanism}

\begin{figure}[!t]
\centering
\includegraphics[width=0.68\linewidth]{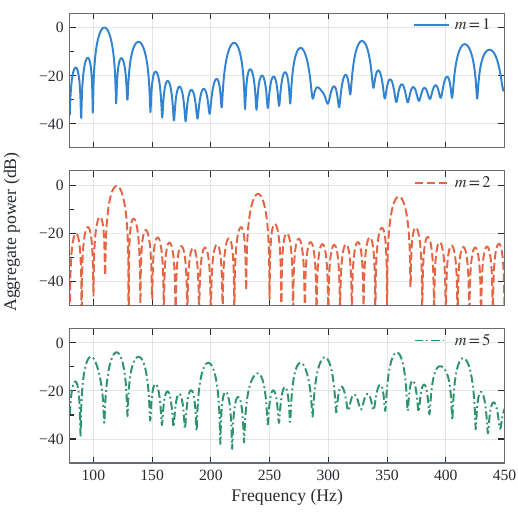}
\caption{Aggregate blade spectra for messages $m=1,2,5$ under the same control command, with a common power reference.}
\label{fig:aggregate_spectra}
\end{figure}

Consider a regular hexarotor with an alphabet of $J=8$.
Fig.~\ref{fig:aggregate_spectra} compares the blade spectra generated by three messages under the same control command, UAV attitude, and scattering realization.
The nullspace inputs preserve the control allocation, but each message changes the distribution of individual rotor speeds.
The resulting shifts of the blade spectral components are visible in the aggregate echo.
Thus, rotor motion that is invisible to the commanded body wrench provides a distinct observable quantity for communication.

The received spectrum is a superposition of contributions from all rotors.
Its peaks reveal BPF values without identifying the rotor that produced each value, and coincident BPFs contribute to the same spectral component.
This motivates detecting messages through the distinct BPF set, as developed in Sec.~\ref{sec:receiver}.

\subsection{Unlabeled Set Detection}
\label{subsec:numerical_receiver}

\begin{figure}[!t]
\centering
\includegraphics[width=0.72\linewidth]{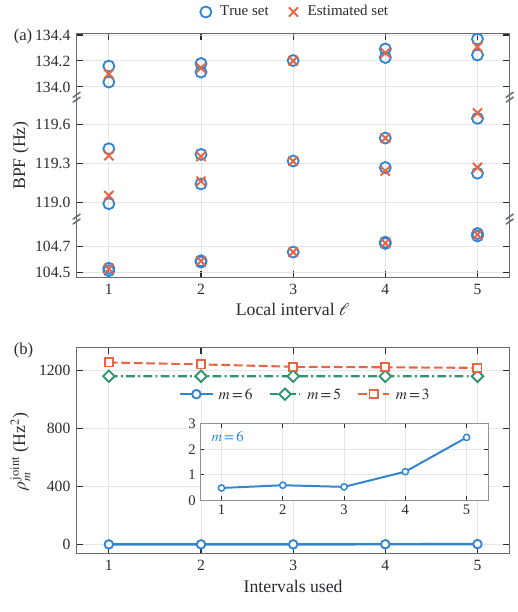}
\caption{Unlabeled BPF set detection during one holding interval with $N=6$ and $J=8$. (a) True and estimated distinct BPF sets in five local intervals. (b) Message compatibility costs accumulated across the intervals.}
\label{fig:unlabeled_detection}
\end{figure}

The receiver fits the finite harmonic model in \eqref{eq:aggregate_bpf_model} to the compensated MIMO-OFDM observations and estimates the distinct BPFs in each local interval.
The corresponding squared BPF set is compared with the candidate sets over the admissible control commands.
All five local intervals share one message, providing additional discrimination even as the control command varies.

Fig.~\ref{fig:unlabeled_detection}(a) follows the true and estimated BPF sets during one holding interval.
BPF trajectories can approach or cross, and equal BPFs appear only once in the distinct set.
The set estimates remain associated with the observed frequencies without imposing a consistent rotor ordering.
Fig.~\ref{fig:unlabeled_detection}(b) shows the corresponding message compatibility costs.
For the transmitted message $m=6$, the accumulated cost remains small, whereas the competing candidates incur larger costs as further local observations are included.
The multiple observations distinguish the common message through its compatibility with a sequence of unlabeled sets.

\begin{figure}[!t]
\centering
\includegraphics[width=0.78\linewidth]{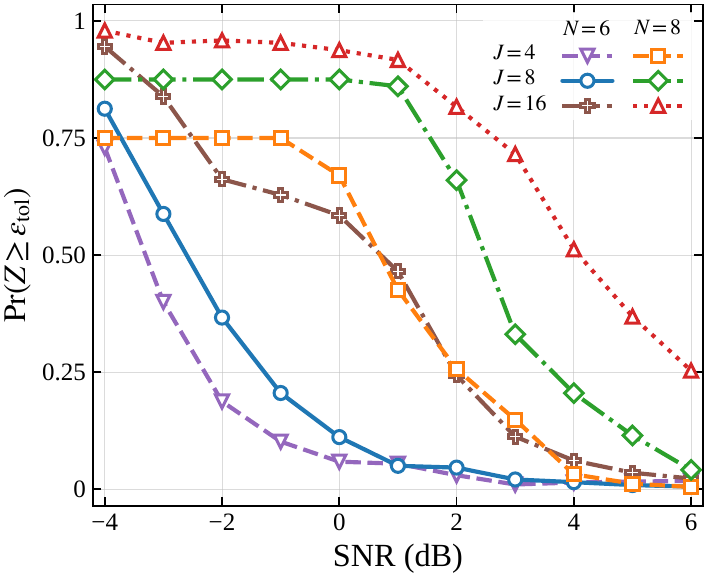}
\caption{Squared BPF set error exceedance probability $\Pr(Z_r\geq\varepsilon_{\rm tol})$ versus aggregate echo SNR for $N\in\{6,8\}$ and $J\in\{4,8,16\}$.}
\label{fig:set_estimation_error}
\end{figure}

The accuracy required for decoding is determined by the separation of the compatible observation sets.
To assess this connection, let $\mathcal G_{r,\ell}$ denote the true distinct squared BPF set at the midpoint of estimation interval $(r,\ell)$, and let $Z_r=\max_{0\leq\ell<N_{\rm h}}d_H(\widehat{\mathcal G}_{r,\ell},\mathcal G_{r,\ell})$ denote the largest squared BPF set error over a holding interval.
Fig.~\ref{fig:set_estimation_error} plots $\Pr(Z_r\geq\varepsilon_{\rm tol})$ for the six codebooks designed at $T_{\rm t}=1$ s.
Each probability is averaged equally across transmitted messages.
The tolerance $\varepsilon_{\rm tol}=D_{\mathcal E}/2$ is defined by the codebook's worst-case observation separation in Sec.~\ref{sec:analysis}.

The exceedance probability decreases with SNR for the considered configurations overall, reflecting more accurate recovery of the aggregate BPF set.
Its dependence on the codebook is also pronounced.
At $0$ dB, the probabilities for $N=6$ are approximately $0.059$, $0.111$, and $0.585$ for $J=4,8,16$, respectively.
A larger alphabet places more messages within the same admissible rotor input region and reduces their minimum observation separation.
For $N=8$, the exceedance probabilities are higher over much of the displayed SNR range, despite the larger control nullspace.
The effective detection margin depends on both the codebook separation and the estimation behavior of the aggregate echo, not solely on the number of nullspace dimensions.
By Proposition~\ref{prop:robust_set_detection}, an estimation error below $\varepsilon_{\rm tol}$ in every local interval suffices for correct message detection.
Fig.~\ref{fig:set_estimation_error} therefore characterizes the frequency of violations of this sufficient condition.

\subsection{Physically Feasible Codebooks}
\label{subsec:numerical_codebook_design}

\begin{figure}[!t]
\centering
\includegraphics[width=0.78\linewidth]{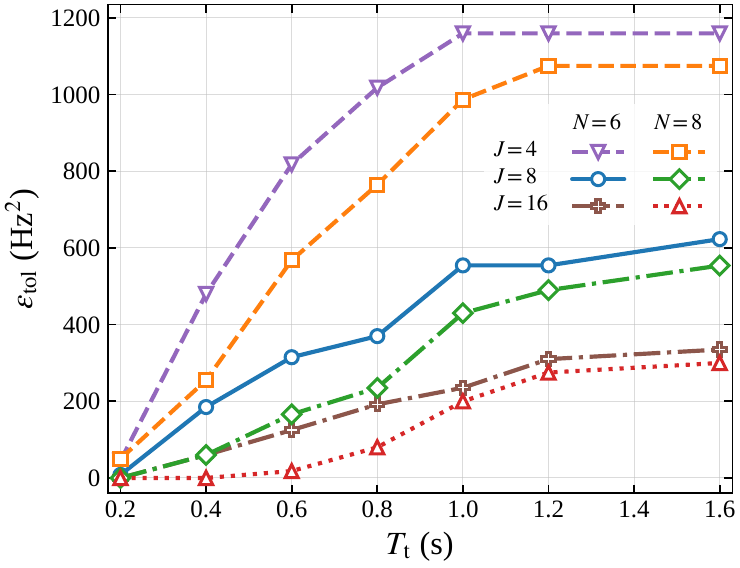}
\caption{Deterministic squared BPF error tolerance $\varepsilon_{\rm tol}$ versus transition duration $T_{\rm t}$ for $N\in\{6,8\}$ and $J\in\{4,8,16\}$.}
\label{fig:robustness_vs_transition}
\end{figure}

The rotor input rate constraint limits how far the communication coordinate can move between consecutive messages.
A longer transition duration enlarges the set of admissible codeword transitions and can increase the separation available to the receiver.
Fig.~\ref{fig:robustness_vs_transition} shows the tolerance obtained from the codebook design in \eqref{eq:robust_codebook_design} as $T_{\rm t}$ varies from $0.2$ to $1.6$ s.
The rotor input range, control envelope, and input rate limits are kept unchanged.

The tolerance generally increases with transition duration.
For $N=6$ and $J=4$, it reaches $1159.6~{\rm Hz}^2$ at $T_{\rm t}=1$ s and remains constant for larger durations in the figure, indicating that the rotor input magnitude limits have become dominant for this codebook.
With $J=8$ and $J=16$, the codebooks continue to gain separation over part of the longer-duration range.
Increasing the alphabet size consistently reduces the obtained tolerance because more distinct messages must be accommodated by the same physical input region.

At $T_{\rm t}=1$ s, the tolerances for $N=6$ are $1159.6$, $554.5$, and $235.3~{\rm Hz}^2$ for $J=4,8,16$, compared with $986.9$, $429.9$, and $199.8~{\rm Hz}^2$ for $N=8$.
The larger nullspace of the octarotor increases the dimension of the available control variations, but it does not by itself maximize the distance between the unlabeled BPF observation sets.
The admissible input region, command uncertainty, and observation separation jointly determine the resulting codebook tolerance.

\subsection{Message Error Performance}
\label{subsec:numerical_reliability}

\begin{figure}[!t]
\centering
\includegraphics[width=0.83\linewidth]{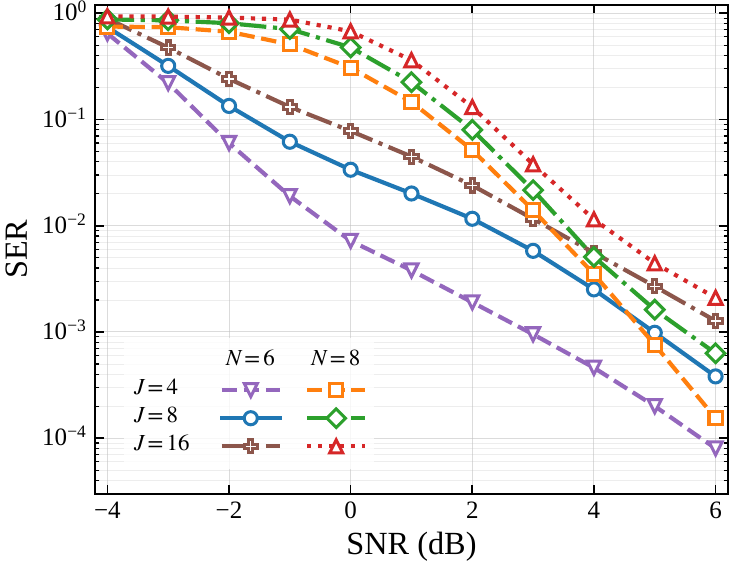}
\caption{Symbol error rate profiles versus aggregate echo SNR for $N\in\{6,8\}$ and $J\in\{4,8,16\}$.}
\label{fig:end_to_end_message_error}
\end{figure}

The threshold exceedance probability in Fig.~\ref{fig:set_estimation_error} describes the sufficient detection condition in Proposition~\ref{prop:robust_set_detection}.
Symbol error rate (SER), in contrast, concerns the final message decision after combining the local compatibility costs.
The final decision also depends on how estimation errors affect the relative compatibility costs of different messages.

Fig.~\ref{fig:end_to_end_message_error} illustrates the SNR dependence of SER across the six combinations of rotor number and alphabet size.
The SER generally decreases with SNR, while larger alphabets are more difficult to distinguish.
Their ordering also emphasizes that the deterministic tolerance alone does not specify SER.
Consequently, the physical codebook tolerance and the statistical error rate describe different aspects of reliability: one characterizes separation under admissible control variation, and the other characterizes decoding performance under noisy observations.

\section{Conclusion}
\label{sec:conclusion}

This paper developed a task-preserving embodied communication framework for multirotor UAVs, integrating control-preserving signaling, sensing-based detection, and physically feasible codebook design.
The results reveal an important tradeoff between communication reliability and efficiency: larger message alphabets carry more information per symbol but reduce detection robustness, while longer symbol transitions can improve sensing distinguishability at the expense of effective communication rate.
Further investigation under realistic flight dynamics and sensing conditions will help establish the practical operating limits of this approach.
More broadly, this work points toward a new capability for autonomous systems: communication can become an integral part of how physical tasks are executed, rather than a separate activity that competes with them.

\bibliographystyle{IEEEtran}
\bibliography{references}

\clearpage
\raggedbottom

\setcounter{section}{0}
\setcounter{subsection}{0}
\renewcommand{\thesection}{\Roman{section}}
\renewcommand{\thesubsection}{\thesection-\Alph{subsection}}
\renewcommand{\theHsection}{supp.\arabic{section}}
\renewcommand{\theHsubsection}{supp.\arabic{section}.\arabic{subsection}}
\setcounter{equation}{0}
\renewcommand{\theequation}{S\arabic{equation}}
\renewcommand{\theHequation}{supp.\arabic{equation}}
\setcounter{figure}{0}
\renewcommand{\thefigure}{S\arabic{figure}}
\renewcommand{\theHfigure}{supp.\arabic{figure}}
\setcounter{table}{0}
\renewcommand{\thetable}{S\arabic{table}}
\renewcommand{\theHtable}{supp.\arabic{table}}
\setcounter{proposition}{0}
\setcounter{theorem}{0}
\setcounter{definition}{0}
\renewcommand{\thetheorem}{S\arabic{theorem}}
\renewcommand{\theHtheorem}{supp.\arabic{theorem}}
\renewcommand{\thedefinition}{S\arabic{definition}}
\renewcommand{\theHdefinition}{supp.\arabic{definition}}
\renewcommand{\theproposition}{S\arabic{proposition}}
\renewcommand{\theHproposition}{supp.\arabic{proposition}}

\twocolumn[
\begin{center}
{\LARGE\bfseries Supplementary Material}
\end{center}
\vspace{0.25em}
]
\section{Additional Technical Details}
\label{supp:sec:additional_details}

\subsection{BPF Estimation}
\label{supp:subsec:local_bpf_estimator}
\label{supp:sec:bpf_estimation}

Consider estimation interval $(r,\ell)$ in Sec.~\ref{subsec:bpf_estimation}.
Its duration is $T_{\rm e}=N_{\rm e}T_{\rm c}$, so it contains $N_{\rm e}$ complete TDM cycles.
Following \eqref{eq:aggregate_bpf_model}, let $\bm Z=\bm Z_{r,\ell}=[\bm z_{r,\ell}[0],\ldots,\bm z_{r,\ell}[N_{\rm e}-1]]\in\C^{N_{\rm T}N_{\rm R}N_{\rm c}\times N_{\rm e}}$.
We suppress $(r,\ell)$ on the candidate frequency vector and temporal design matrix below, but retain these indices on the residual and the selected order.

Let $\mathcal K=\{-K,\ldots,-1,1,\ldots,K\}$ contain the retained nonzero harmonic orders.
The BPF operating interval and retained harmonics satisfy the conditions in Sec.~\ref{subsec:bpf_estimation}.
For a candidate vector of $R$ distinct BPFs $\bm f=[f_1,\ldots,f_R]^{\mathsf T}$, define $\bm\Phi(\bm f)\in\C^{N_{\rm e}\times(1+2KR)}$ to contain $\bm1$ and the temporal columns
\[
\bm v(hf_j)=
[1,e^{\jmath2\pi hf_jT_{\rm c}},\ldots,e^{\jmath2\pi hf_j(N_{\rm e}-1)T_{\rm c}}]^{\mathsf T},
\]
for $j=1,\ldots,R$ and $h\in\mathcal K$.
Coincident harmonic frequencies can produce repeated columns in this unmerged parameterization, which are handled by the pseudoinverse below.
For fixed $\bm f$, the complex coefficients over all measurement dimensions are linear nuisance parameters.
Let $\bm\Pi(\bm f)\triangleq\bm I_{N_{\rm e}}-\bm\Phi(\bm f)\bm\Phi^\dagger(\bm f)$ denote the projector onto the orthogonal complement of the fitted temporal subspace.
Eliminating the linear coefficients gives the multicomponent variable projection estimator \cite{Golub1973VariableProjection}
\begin{equation}
\widehat{\bm f}_R
=\underset{\substack{\bm f\in[f_{\min},f_{\max}]^R\\ f_i\neq f_j,\ 1\leq i<j\leq R}}{\arg\min}
\|\bm Z\bm\Pi(\bm f)\|_{\rm F}^2,
\label{eq:local_bpf_estimator}
\end{equation}
where $R\leq N$ is a candidate number of distinct BPF components and $\widehat{\bm f}_R=\widehat{\bm f}_{R,r,\ell}$.
The main identifiability condition $N_{\rm e}\geq4KN+1$ also implies $N_{\rm e}>1+2KR$ for every candidate order $R\leq N$.
Substituting this fit into the normalized multichannel residual gives
\begin{equation}
L_{R,r,\ell}\triangleq
\frac{\|\bm Z\bm\Pi(\widehat{\bm f}_R)\|_{\rm F}^2}
{N_{\rm T}N_{\rm R}N_{\rm c}}.
\label{eq:bpf_fitting_residual}
\end{equation}
The normalization does not alter the fitted frequencies.
Under noise and local model error, the receiver compares candidate orders using the BIC-type penalized residual \cite{Schwarz1978BIC}
\begin{equation}
\begin{aligned}
\widehat R_{r,\ell}=\underset{1\leq R\leq N}{\arg\min}\,\bigg\{&\frac{2L_{R,r,\ell}}{\sigma_{\rm e}^2}\\
&+\left[2(1+2KR)+\frac{R}{N_{\rm T}N_{\rm R}N_{\rm c}}\right]\log N_{\rm e}\bigg\},
\end{aligned}
\label{eq:bpf_order_selection}
\end{equation}
where $\sigma_{\rm e}^2$ denotes the effective compensated sample noise variance.
The selected frequencies $\widehat{\bm f}_{\widehat R_{r,\ell},r,\ell}$ form the estimated set $\widehat{\mathcal F}_{r,\ell}$ used in Sec.~\ref{subsec:message_detection}.

When the exact finite harmonic model holds, the model class requires every candidate BPF to have a nonzero fitted aggregate fundamental coefficient.
Among all admissible exact fits, the receiver selects the smallest distinct order.
This removes zero coefficient extensions of an otherwise identical model and, under Proposition~\ref{prop:bpf_set_identifiability}, returns the true distinct order.
With residual error, the estimated order is given by \eqref{eq:bpf_order_selection}.
When all rotor BPFs are separated, the physical order is $R=N$, whereas exact coincidences reduce the number of distinct BPFs.

The coefficient matrix eliminated in \eqref{eq:local_bpf_estimator} absorbs the array response, TDM slot dependent phase, scattering coefficients, and the instantaneous attitude.
The preceding BPF estimate and the rotor input rate bound can initialize the optimization in later intervals.
The admissible search itself remains over the complete prescribed BPF interval, so an error in a previous estimate does not exclude the true BPF from the candidate domain.

The input rate bound in \eqref{eq:input_rate_bound}, together with $f_i(t)=\kappa\sqrt{u_i(t)}$, bounds BPF variation:
\[
|\dot f_i(t)|
=
\frac{\kappa^2|\dot u_i(t)|}{2f_i(t)}
\leq
\frac{\kappa^2\dot u_{\max}}{2f_{\min}}.
\]
For reference times separated by $\Delta t$, the true BPF therefore satisfies
\[
|f_i(t+\Delta t)-f_i(t)|
\leq
\frac{\kappa^2\dot u_{\max}}{2f_{\min}}\Delta t.
\]
This bound motivates initialization from a coarse harmonic spectrum or from a preceding estimate \cite{Setlur2011Helicopter}.
It is not used as a hard search restriction around an estimated frequency.

\subsection{Finite Exact Compatibility Test}
\label{supp:subsec:finite_exact_compatibility}
\label{supp:sec:receiver_detection}

The rank-four structure of the minimum-norm control allocation allows a finite test for a noiseless squared BPF set, without searching continuously over the unknown control command.
Since $\rank(\bm B_N^\dagger)=4$, there exists a four-element rotor index set $I$ for which $[\bm B_N^\dagger]_{I,:}$, the submatrix formed by selecting the rows indexed by $I$, is nonsingular.

\begin{proposition}[Finite Exact Compatibility Test]
\label{prop:four_anchor_compatibility}
Fix a candidate message $m$ and consider a noiseless observed squared BPF set $\mathcal G$ containing $R$ distinct values.
Every control command $\bm w\in\mathcal W_{\mathcal E}$ satisfying $\mathcal G_m(\bm w)=\mathcal G$ is generated by at least one ordered four-tuple $\bm\gamma_I\in\mathcal G^4$ through
\begin{equation}
\bm w
=
[\bm B_N^\dagger]_{I,:}^{-1}
\left(
\frac{\bm\gamma_I}{\kappa^2}
-[\bm T_N\bm q_m]_I
\right).
\label{eq:four_anchor_control}
\end{equation}
Hence exact compatibility can be decided by generating at most $R^4$ control candidates and checking membership in $\mathcal W_{\mathcal E}$ and equality of the complete generated set with $\mathcal G$.
\end{proposition}

A \hyperref[supp:subsec:four_anchor_proof]{proof} is provided in Supplementary Section~\ref{supp:sec:mathematical_proofs}.
Allowing repeated entries in $\bm\gamma_I$ incorporates coincident BPFs.
The opposite pair decomposition in Sec.~\ref{sec:nullspace} further organizes candidate assignments by splitting the four control components between pair averages and pair differences, as discussed in Supplementary Section~\ref{supp:subsec:pair_structured_detection}.

\subsection{Compatibility Cost Computation}
\label{supp:subsec:finite_compatibility_opt}

The same set formulation gives an exact finite optimization for \eqref{eq:local_message_compatibility} when $\mathcal W_{\mathcal E}$ has a bounded polyhedral representation.
For a fixed message $m$, define the $N$ generated values before removing repetitions as
\[
g_i(\bm w)
\triangleq
\kappa^2\left(
[\bm B_N^\dagger\bm w]_i+[\bm T_N\bm q_m]_i
\right),
\qquad i=1,\ldots,N,
\]
and write the observed set as $\widehat{\mathcal G}=\{\widehat g_1,\ldots,\widehat g_{\widehat R}\}$.
For any $\varepsilon\geq0$, the condition $d_H(\widehat{\mathcal G},\mathcal G_m(\bm w))\leq\varepsilon$ holds if and only if
\[
\begin{aligned}
&\forall i,\ \exists j:\ |g_i(\bm w)-\widehat g_j|\leq\varepsilon,\\
&\forall j,\ \exists i:\ |g_i(\bm w)-\widehat g_j|\leq\varepsilon.
\end{aligned}
\]
The two conditions require coverage in both directions and do not impose a one-to-one assignment.
Hence the same observed value may cover several generated values and vice versa, and coincident generated BPFs only repeat an identical coverage requirement.

There are finitely many relations between the $N$ generated values and the $\widehat R$ observed values that cover every index on both sides.
For any fixed relation, the absolute-value constraints above are linear in $(\bm w,\varepsilon)$ because each $g_i(\bm w)$ is affine in $\bm w$; minimizing $\varepsilon$ over that relation and the polyhedral set $\mathcal W_{\mathcal E}$ is therefore an LP.
Enumerating the finite covering relations gives the exact compatibility cost.
Equivalently, binary relation variables can encode the covering choices in a mixed-integer linear program using finite bounds supplied by the bounded control set.
Thus, the continuous four-dimensional control variable need not be discretized.

\subsection{Opposite Pair Simplification}
\label{supp:subsec:pair_structured_detection}

The four-index construction treats $\bm B_N^\dagger$ as a general matrix of rank four.
The opposite pair structure in Sec.~\ref{sec:nullspace} shows how the same four unknown control components split between pair averages and pair differences.
Using $\bm B_N^\dagger=\bm B_N^{\mathsf T}(\bm B_N\bm B_N^{\mathsf T})^{-1}$ and the row orthogonality established in the \hyperref[app:regular_allocation_rank]{supplementary proof}, the $i$th entry of the minimum-norm allocation is
\[
u_{0,i}
=
\frac{F}{Nk_{\rm f}}
+\frac{2M_x\sin\vartheta_i}{Nk_{\rm f}L}
-\frac{2M_y\cos\vartheta_i}{Nk_{\rm f}L}
+\frac{M_z\sigma_i}{Nk_{\rm m}}.
\]
Taking the average and difference within each opposite pair gives the following control components.
The pair average vector is
\[
\bm\mu_0
=
\begin{cases}
\dfrac{F}{Nk_{\rm f}}\bm1,
&N\equiv2\pmod4,\\[2mm]
\dfrac{F}{Nk_{\rm f}}\bm1+
\dfrac{M_z}{Nk_{\rm m}}\bm\sigma,
&N\equiv0\pmod4,
\end{cases}
\]
whereas the pair difference vector is
\[
\bm d_0
=
\frac{2M_x}{Nk_{\rm f}L}\bm h_{\rm s}
-
\frac{2M_y}{Nk_{\rm f}L}\bm h_{\rm c}
+
\begin{cases}
\dfrac{M_z}{Nk_{\rm m}}\bm\sigma,
&N\equiv2\pmod4,\\[2mm]
\bm0,
&N\equiv0\pmod4.
\end{cases}
\]
For $N\equiv2\pmod4$, pair averages depend only on $F$, and pair differences depend on $(M_x,M_y,M_z)$.
For $N\equiv0\pmod4$, pair averages depend on $(F,M_z)$, and pair differences depend on $(M_x,M_y)$.
This separation organizes candidate assignments to opposite pair slots in the compatibility test.

For $N=6$, $\mathcal D_6=\{\bm0\}$ and the communication variation is identical for the two members of each opposite pair.
Consider the case in which all six observed BPFs are distinct.
An exhaustive assignment of these values to six logical rotor slots has $6!$ possibilities.
Swapping the two values inside any of the three opposite pairs leaves the three pair averages unchanged and hence leaves the recovered communication coordinate unchanged.
The three independent pair swaps form a group of $2^3$ elements, reducing the number of distinct communication coordinate assignments to at most $6!/2^3=90$.
This reduction applies only to distinct communication coordinate evaluations.
The admissibility of the associated control candidates must still be checked for the corresponding rotor assignments.

\subsection{Codebook Distance Computation}
\label{supp:subsec:pairwise_distance_opt}

The same finite formulation evaluates the pairwise separation in \eqref{eq:observation_set_distance}.
For fixed messages $m\neq m'$, let $g_i(\bm w)$ denote the values generated by $m$ as above and define $g'_j(\bm w')=\kappa^2([\bm B_N^\dagger\bm w']_j+[\bm T_N\bm q_{m'}]_j)$ for $m'$.
For any $\varepsilon\geq0$, the Hausdorff distance between their generated sets is at most $\varepsilon$ exactly when
\[
\begin{aligned}
&\forall i,\ \exists j:\ |g_i(\bm w)-g'_j(\bm w')|\leq\varepsilon,\\
&\forall j,\ \exists i:\ |g_i(\bm w)-g'_j(\bm w')|\leq\varepsilon.
\end{aligned}
\]
For a bounded polyhedral $\mathcal W_{\mathcal E}$, fixing the covering relations yields an LP in $(\bm w,\bm w',\varepsilon)$ with $\bm w,\bm w'\in\mathcal W_{\mathcal E}$.
Finite LP enumeration or an equivalent MILP therefore computes the minimum separation for each message pair without discretizing either control command.

\section{Rotor Response Derivation}
\label{app:response_derivation}

Let $\mathcal B$ denote a body surface expressed in the body frame.
A point $\bm r_{\rm b}\in\mathcal B$ has world coordinate $\bm p_{\rm b}(\bm r_{\rm b},t)=\bm p(t)+\bm Q(t)\bm r_{\rm b}$.
The propagation distance from transmit element $p$ through this point to receive element $a$ is $D_{{\rm b},ap}(\bm r_{\rm b},t)=\|\bm p_{\rm b}(\bm r_{\rm b},t)-\bm p_{{\rm T},p}\|_2+\|\bm p_{{\rm R},a}-\bm p_{\rm b}(\bm r_{\rm b},t)\|_2$.
The body response at frequency $f_k$ is represented by $H_{{\rm b},ap}(f_k,t)=\int_{\mathcal B}\zeta_{\rm b}(\bm r_{\rm b},f_k,t)e^{-\jmath2\pi f_kD_{{\rm b},ap}(\bm r_{\rm b},t)/c_0}\,\mathrm dS$, where $\zeta_{\rm b}$ contains the local scattering coefficient and propagation amplitude.

We next derive the response of rotor $i$.
Let $\phi_i(t)$ denote the angular position of a reference blade in the rotor plane, with $\dot\phi_i(t)=-\sigma_i\Omega_i(t)$.
The angle of blade $b\in\{0,\ldots,N_{\rm b}-1\}$ is $\phi_{i,b}(t)=\phi_i(t)+2\pi b/N_{\rm b}$.
For radial coordinate $\xi\in[0,L_{\rm b}]$, a point on blade $b$ has world coordinate $\bm p_{i,b}(\xi,t)=\bm p_i(t)+\xi\bm Q(t)\bm e_{\rm r}(\phi_{i,b}(t))$.
Here, $L_{\rm b}>0$ is the blade length.
The radial unit vector in the rotor plane is $\bm e_{\rm r}(\phi)=[\cos\phi,\sin\phi,0]^{\mathsf T}$.
The exact propagation distance through this blade point is $D_{i,b,ap}(\xi,t)=\|\bm p_{i,b}(\xi,t)-\bm p_{{\rm T},p}\|_2+\|\bm p_{{\rm R},a}-\bm p_{i,b}(\xi,t)\|_2$.
Modeling each identical blade as a uniform distribution of scattering points along its radial span, its contribution is $H_{i,b,ap}(f_k,t)=\zeta_i(f_k,t)L_{\rm b}^{-1}\int_0^{L_{\rm b}}e^{-\jmath2\pi f_kD_{i,b,ap}(\xi,t)/c_0}\,\mathrm d\xi$ \cite{Martin1990Propeller,Cai2019MultiPropeller,Costa2025DistributedISAC}, where $\zeta_i(f_k,t)$ is the complex scattering coefficient of rotor $i$.

To expose the effect of blade rotation, let $\bm a_{i,b}(t)=\bm Q(t)\bm e_{\rm r}(\phi_{i,b}(t))$ denote the blade radial direction in the world frame.
Since $L_{\rm b}$ is small relative to the propagation distances, we expand the path about the rotor center.
Define the unit directions $\bm n_{{\rm T},i,p}(t)=[\bm p_{{\rm T},p}-\bm p_i(t)]/\|\bm p_{{\rm T},p}-\bm p_i(t)\|_2$ and $\bm n_{{\rm R},i,a}(t)=[\bm p_{{\rm R},a}-\bm p_i(t)]/\|\bm p_{{\rm R},a}-\bm p_i(t)\|_2$.
The derivatives of the two path segments at $\xi=0$ are
\[
\begin{aligned}
\left.\frac{\partial}{\partial\xi}
\|\bm p_i+\xi\bm a_{i,b}-\bm p_{{\rm T},p}\|_2
\right|_{\xi=0}
&=-\bm n_{{\rm T},i,p}^{\mathsf T}\bm a_{i,b},\\
\left.\frac{\partial}{\partial\xi}
\|\bm p_{{\rm R},a}-\bm p_i-\xi\bm a_{i,b}\|_2
\right|_{\xi=0}
&=-\bm n_{{\rm R},i,a}^{\mathsf T}\bm a_{i,b},
\end{aligned}
\]
where the time arguments are omitted within this display.
Hence, $D_{i,b,ap}(\xi,t)\approx D_{i,ap}(t)-\xi\beta_{i,b,ap}(t)$, with $\beta_{i,b,ap}(t)=[\bm n_{{\rm T},i,p}(t)+\bm n_{{\rm R},i,a}(t)]^{\mathsf T}\bm Q(t)\bm e_{\rm r}(\phi_{i,b}(t))$.
The quantity $\beta_{i,b,ap}(t)$ is the projection of the blade radial direction onto the sum of the transmit and receive directions.

Substituting the path expansion into the blade integral and evaluating the integral gives
\begin{equation}
\begin{aligned}
H_{i,b,ap}(f_k,t)
&\approx
\zeta_i(f_k,t)
e^{-\jmath2\pi f_kD_{i,ap}(t)/c_0}\\
&\quad\times
e^{\jmath\pi f_kL_{\rm b}\beta_{i,b,ap}(t)/c_0}\\
&\quad\times
\sinc\left(
\frac{\pi f_kL_{\rm b}}{c_0}\beta_{i,b,ap}(t)
\right),
\end{aligned}
\label{eq:blade_closed_form}
\end{equation}
where $\sinc(x)=\sin(x)/x$.
The exponential and sinc terms describe the phase and amplitude modulation produced by blade rotation.
The $N_{\rm b}$ blade responses add coherently, giving
\begin{equation}
H_{i,ap}(f_k,t)
=
\sum_{b=0}^{N_{\rm b}-1}H_{i,b,ap}(f_k,t).
\label{eq:rotor_continuous_response}
\end{equation}
Combining \eqref{eq:blade_closed_form} and \eqref{eq:rotor_continuous_response} shows that all blade contributions share the phase associated with the rotor center, while the remaining factors describe the modulation produced by blade rotation.

To obtain a blade modulation shared across the transmit elements, receive elements, and subcarriers, we evaluate the blade response from the transmit and receive array centers at the reference frequency $f_{\rm c}$.
Define $\bar{\bm n}_{{\rm T},i}(t)=[\bar{\bm p}_{\rm T}-\bm p_i(t)]/\|\bar{\bm p}_{\rm T}-\bm p_i(t)\|_2$ and $\bar{\bm n}_{{\rm R},i}(t)=[\bar{\bm p}_{\rm R}-\bm p_i(t)]/\|\bar{\bm p}_{\rm R}-\bm p_i(t)\|_2$.
The corresponding blade projection is $\bar\beta_{i,b}(t)=[\bar{\bm n}_{{\rm T},i}(t)+\bar{\bm n}_{{\rm R},i}(t)]^{\mathsf T}\bm Q(t)\bm e_{\rm r}(\phi_{i,b}(t))$.
The blade modulation coefficient is then defined as
\begin{equation}
\begin{aligned}
\psi_i(t)
&=
\zeta_i(f_{\rm c},t)
\sum_{b=0}^{N_{\rm b}-1}
e^{\jmath\pi f_{\rm c}L_{\rm b}\bar\beta_{i,b}(t)/c_0}\\
&\quad\times
\sinc\left(
\frac{\pi f_{\rm c}L_{\rm b}}{c_0}\bar\beta_{i,b}(t)
\right).
\end{aligned}
\label{eq:blade_modulation_definition}
\end{equation}
The coefficient $\psi_i(t)$ is the blade modulation coefficient of rotor $i$ after removing the propagation phase associated with the rotor center.
It contains the rotor scattering coefficient and the amplitude and phase modulation produced by blade rotation.

The blade response at the actual transmit element, receive element, and subcarrier generally differs from the common response in \eqref{eq:blade_modulation_definition}.
Define this remaining variation by $e_{i,ap}(f_k,t)\triangleq H_{i,ap}(f_k,t)-\upsilon_{i,ap}(f_k,t)\psi_i(t)$.
By construction, this definition gives the factorization in \eqref{eq:factorized_rotor_response}.
Under the blade model above, $e_{i,ap}(f_k,t)$ contains the variation of the blade response across the transmit and receive apertures and the frequency band, together with the higher order terms omitted in the path expansion.
Hence, $\upsilon_{i,ap}(f_k,t)$ retains the spatial and delay variation associated with the rotor center, whereas $\psi_i(t)$ retains the temporal modulation produced by blade rotation.

It remains to establish the temporal structure of $\psi_i(t)$.
Over one blade passage period, we locally treat the UAV position and attitude, the rotor speed, and $\zeta_i(f_{\rm c},t)$ as constant.
One blade passage then takes $T_i=2\pi/(N_{\rm b}\Omega_i(t))=1/f_i(t)$.
Since $\dot\phi_i(t)=-\sigma_i\Omega_i(t)$, $\phi_{i,b}(t+T_i)\equiv\phi_{i,b-\sigma_i}(t)\pmod{2\pi}$, where the blade index is interpreted modulo $N_{\rm b}$.
Advancing by one blade passage therefore only permutes the terms in \eqref{eq:blade_modulation_definition}.
Because the blades are identical, their sum is unchanged, giving $\psi_i(t+T_i)=\psi_i(t)$ under the local model.
When the slowly varying quantities are restored, this periodicity holds approximately over each blade passage period.
The local Fourier spectrum can therefore contain the BPF $f_i(t)$ and its harmonics.
The relative orientations of the transmitter, receiver, and rotor affect the harmonic coefficients, whereas the BPF itself is determined by $N_{\rm b}$ and $\Omega_i(t)$ through \eqref{eq:bpf}.

\section{Proofs}
\label{supp:sec:mathematical_proofs}

\begin{proof}[Row rank of the allocation matrix]
\phantomsection\label{app:regular_allocation_rank}
Let the rotor index start at $\iota=0$, so that $\vartheta_{\iota+1}=2\pi\iota/N$ and $\sigma_{\iota+1}=(-1)^\iota$, and define the full yaw direction vector $\bm\sigma_N=[\sigma_1,\ldots,\sigma_N]^{\mathsf T}$.
The standard sums over the $N$th roots of unity give $\sum_{\iota=0}^{N-1}e^{\jmath2\pi \iota/N}=\sum_{\iota=0}^{N-1}e^{\jmath4\pi \iota/N}=0$.
The first equality shows that the sine and cosine vectors are orthogonal to $\bm1$.
The real and imaginary parts of the second give $\sum_{i=1}^{N}\sin\vartheta_i\cos\vartheta_i=0$ and $\sum_{i=1}^{N}\sin^2\vartheta_i=\sum_{i=1}^{N}\cos^2\vartheta_i=N/2$.
Thus, $\bm1$, $[\sin\vartheta_i]_{i=1}^{N}$, and $[\cos\vartheta_i]_{i=1}^{N}$ are mutually orthogonal and nonzero.

Since $N$ is even, $\sum_{\iota=0}^{N-1}(-1)^\iota=0$.
Moreover, $\sum_{\iota=0}^{N-1}(-1)^\iota e^{\jmath2\pi \iota/N}=\sum_{\iota=0}^{N-1}(-e^{\jmath2\pi/N})^\iota=0$ because $(-e^{\jmath2\pi/N})^N=1$ and $-e^{\jmath2\pi/N}\neq1$ for $N\geq4$.
Its real and imaginary parts show that $\bm\sigma_N$ is orthogonal to the cosine and sine vectors.
Since $\|\bm\sigma_N\|_2^2=N$, all four rows of $\bm B_N$ are nonzero and mutually orthogonal.
Therefore, $\rank(\bm B_N)=4$.
\end{proof}

\begin{proof}[Proof of Proposition~\ref{prop:pair_control_separation}]
\phantomsection\label{app:pair_control_separation}
If $N\equiv2\pmod4$, then $N_{\rm p}$ is odd, so $1+(-1)^{N_{\rm p}}=0$ and $1-(-1)^{N_{\rm p}}=2$.
Equations~\eqref{eq:pair_same_control} and \eqref{eq:pair_opposite_control} then show that $\bm R_{+}\bm\delta_{+}$ can contribute only to $F$, whereas $\bm R_{-}\bm\delta_{-}$ can contribute only to $M_x$, $M_y$, and $M_z$.
If $N\equiv0\pmod4$, then $N_{\rm p}$ is even, so the two factors become $2$ and $0$, respectively.
The pair average component can then contribute only to $F$ and $M_z$, whereas the pair difference component can contribute only to $M_x$ and $M_y$.
In either case, the possible nonzero entries of the two control vectors are disjoint.
Therefore, their sum is zero if and only if both vectors are zero.
\end{proof}

\begin{proof}[Proof of Theorem~\ref{thm:nullspace_decomposition}]
\phantomsection\label{app:nullspace_decomposition}
By \eqref{eq:pair_representation}, every input variation $\Delta\bm u$ has a unique representation as $\Delta\bm u=\bm R_{+}\bm\delta_{+}+\bm R_{-}\bm\delta_{-}$.
Proposition~\ref{prop:pair_control_separation} shows that $\bm B_N\Delta\bm u=\bm0$ if and only if $\bm B_N\bm R_{+}\bm\delta_{+}=\bm0$ and $\bm B_N\bm R_{-}\bm\delta_{-}=\bm0$.
By the definitions of $\mathcal S_N$ and $\mathcal D_N$, these conditions are equivalent to $\bm\delta_{+}\in\mathcal S_N$ and $\bm\delta_{-}\in\mathcal D_N$, respectively.
Hence, $\ker(\bm B_N)=\bm R_{+}\mathcal S_N+\bm R_{-}\mathcal D_N$.
Moreover, $\bm R_{+}^{\mathsf T}\bm R_{-}=\bm0$, so the two subspaces are orthogonal and intersect only at the zero vector.
Their sum is therefore direct, proving \eqref{eq:nullspace_decomposition}.

It remains to establish the dimensions of $\mathcal S_N$ and $\mathcal D_N$.
When $N\equiv0\pmod4$, $N_{\rm p}$ is even.
The vectors $\bm1$ and $\bm\sigma$ are linearly independent because $\bm\sigma$ contains both signs, giving $\dim\mathcal S_N=N_{\rm p}-2$.
The vectors $\bm h_{\rm s}$ and $\bm h_{\rm c}$ are also linearly independent because $h_{{\rm s},1}=0$, $h_{{\rm c},1}=1$, and $h_{{\rm s},2}=\sin(\pi/N_{\rm p})\neq0$.
Hence, $\dim\mathcal D_N=N_{\rm p}-2$.

When $N\equiv2\pmod4$, $N_{\rm p}$ is odd and at least three.
Since $\mathcal S_N=\operatorname{span}(\bm1)^{\perp}$, we have $\dim\mathcal S_N=N_{\rm p}-1$.
The same argument shows that $\bm h_{\rm s}$ and $\bm h_{\rm c}$ are linearly independent.
To show that $\bm\sigma\notin\operatorname{span}(\bm h_{\rm s},\bm h_{\rm c})$, let $x=\pi/N_{\rm p}$ and suppose that $a\bm h_{\rm s}+b\bm h_{\rm c}=\bm\sigma$.
The first coordinate gives $b=1$, and the second gives $a=-(1+\cos x)/\sin x$.
Substituting these values into the third coordinate gives $-1-2\cos x=1$, which would require $\cos x=-1$.
This is impossible for $N_{\rm p}\geq3$.
Thus, $\bm h_{\rm s}$, $\bm h_{\rm c}$, and $\bm\sigma$ are linearly independent, giving $\dim\mathcal D_N=N_{\rm p}-3$.

In both cases, $\dim\mathcal S_N+\dim\mathcal D_N=N-4$, consistent with $\dim\ker(\bm B_N)=N-4$.
\end{proof}

\begin{proof}[Proof of Proposition~\ref{prop:bpf_set_identifiability}]
\phantomsection\label{supp:subsec:bpf_identifiability_proof}
Consider two admissible exact representations of the same local observations with distinct BPF sets $\mathcal F$ and $\mathcal F'$, of orders $R,R'\leq N$.
Subtract the two representations, combine all terms having the same sampled exponential node, and delete any resulting zero coefficient.
The difference can be written as
\[
\bm0
=
\sum_{u=1}^{U}\bm d_u\mu_u^s,
\qquad
s=0,\ldots,N_{\rm e}-1,
\]
where the $\mu_u$ are distinct.
Each candidate model contributes at most $2KR$ or $2KR'$ nonzero harmonic nodes, and the two DC terms combine into at most one node.
Hence
\[
U\leq1+2K(R+R')\leq1+4KN.
\]
Because $N_{\rm e}\geq4KN+1\geq U$, the first $U$ time samples form a square Vandermonde matrix with distinct nodes and therefore full rank.
It follows that every merged coefficient vector $\bm d_u$ is zero.

It remains to identify which of these spectral nodes are BPF fundamentals.
The retained harmonics satisfy $Kf_{\max}<1/(2T_{\rm c})$, so continuous frequencies in the retained range map injectively to their sampled exponential nodes.
For $K\geq2$, $f_{\max}<2f_{\min}$ gives $hf\geq2f_{\min}>f_{\max}$ for every $f\in[f_{\min},f_{\max}]$ and positive order $h\geq2$.
Thus, no retained positive higher harmonic can lie in the positive fundamental interval.
Negative retained harmonics remain on the negative side of the slow time Nyquist interval.
For $K=1$, there are no retained higher harmonics.
Consequently, every nonzero spectral line in $[f_{\min},f_{\max}]$ is a fundamental.
Since each admissible distinct BPF has a nonzero aggregate fundamental coefficient, equality of the merged spectral representations forces $\mathcal F=\mathcal F'$.

If the distinct order is known to equal $R$ and both candidate models are restricted to that order, the same argument gives $U\leq1+4KR$, so $N_{\rm e}\geq4KR+1$ is sufficient.

The uniform threshold is also worst case tight within the present model class of freely varying complex harmonic coefficients.
Assume the allowed BPF interval has nonzero width.
Choose two disjoint $N$ point BPF sets so that no retained nonzero harmonic frequency coincides across or within the two models.
Their combined difference then has exactly $U=1+4KN$ distinct exponential nodes.
With only $N_{\rm e}=U-1=4KN$ samples, the corresponding $(U-1)\times U$ Vandermonde matrix has a one dimensional nullspace.
Every entry of a nonzero null vector is nonzero, since otherwise at most $U-1$ distinct Vandermonde columns would be linearly dependent.
Assigning these entries to the DC difference and to the harmonic coefficients of the two candidate models yields two different BPF sets with nonzero fundamental coefficients and identical observations over the $4KN$ samples.
Taking prefixes gives the same lack of a uniform guarantee for any smaller sample count.
Hence $4KN+1$ is the minimum uniform sample threshold for deterministic identifiability over this free coefficient model.

The argument applies to the exact locally constant harmonic model.
Effects outside that model enter the residual of \eqref{eq:aggregate_bpf_model} and are reflected in the BPF set estimation error used by the detector in Sec.~\ref{subsec:error_analysis}.
\end{proof}

\begin{proof}[Proof of Proposition~\ref{prop:four_anchor_compatibility}]
\phantomsection\label{supp:subsec:four_anchor_proof}
Since $\bm B_N$ has full row rank four, $\bm B_N^\dagger\in\R^{N\times4}$ has rank four.
Hence there exists a four-element rotor index set $I$ such that $[\bm B_N^\dagger]_{I,:}$ is nonsingular.

Fix message $m$ and suppose $\bm w$ is compatible with a noiseless observed set $\mathcal G$, i.e., $\mathcal G_m(\bm w)=\mathcal G$.
For each selected rotor $i\in I$, the generated value $\gamma_i=\kappa^2([\bm B_N^\dagger\bm w]_i+[\bm T_N\bm q_m]_i)$ belongs to $\mathcal G$.
Collecting these values in $\bm\gamma_I$ gives
\[
[\bm B_N^\dagger]_{I,:}\bm w
=\frac{\bm\gamma_I}{\kappa^2}-[\bm T_N\bm q_m]_I.
\]
Nonsingularity then gives \eqref{eq:four_anchor_control}.
If $\mathcal G$ contains $R$ distinct values, there are at most $R^4$ ordered choices for $\bm\gamma_I$.
Repeated choices are allowed and represent the case in which several selected rotors share the same BPF.
Therefore every compatible control command appears in this finite candidate list.
Checking $\bm w\in\mathcal W_{\mathcal E}$ and then regenerating the complete set $\mathcal G_m(\bm w)$ removes candidates that do not satisfy the full observation.
\end{proof}

\begin{proof}[Proof of Proposition~\ref{prop:robust_set_detection}]
\phantomsection\label{supp:subsec:robust_set_detection_proof}
Suppose message $m$ is transmitted.
For every BPF estimation interval $\ell$, the actual midpoint control command $\bm w_{r,\ell}$ is admissible, so by \eqref{eq:local_message_compatibility},
\[
\rho_{m,r,\ell}
\leq
 d_H\!\left(
\widehat{\mathcal G}_{r,\ell},
\mathcal G_m(\bm w_{r,\ell})
\right)
\leq\varepsilon_g.
\]
Consequently, $\rho_{m,r}^{\rm joint}\leq\varepsilon_g$.

Now consider any competing message $m'\neq m$ and any $\bm w'\in\mathcal W_{\mathcal E}$.
The triangle inequality of the Hausdorff distance gives
\[
\begin{aligned}
d_H\!\left(
\widehat{\mathcal G}_{r,\ell},
\mathcal G_{m'}(\bm w')
\right)
&\geq
 d_H\!\left(
\mathcal G_m(\bm w_{r,\ell}),
\mathcal G_{m'}(\bm w')
\right)\\
&\quad-
 d_H\!\left(
\widehat{\mathcal G}_{r,\ell},
\mathcal G_m(\bm w_{r,\ell})
\right)\\
&\geq
D_{\mathcal E}(\mathcal C_J)-\varepsilon_g.
\end{aligned}
\]
Taking the infimum over $\bm w'$ yields $\rho_{m',r,\ell}\geq D_{\mathcal E}(\mathcal C_J)-\varepsilon_g$ for every BPF estimation interval.
Hence $\rho_{m',r}^{\rm joint}\geq D_{\mathcal E}(\mathcal C_J)-\varepsilon_g$.
If $D_{\mathcal E}(\mathcal C_J)>2\varepsilon_g$, every competing message has joint cost strictly larger than $\varepsilon_g$, whereas the transmitted message has cost at most $\varepsilon_g$.
The minimizer in \eqref{eq:message_detector} is therefore uniquely $m$.
\end{proof}

\begin{proof}[Proof of Theorem~\ref{thm:packet_support}]
\phantomsection\label{app:packet_support}
Let a packet satisfy $\chi(t)\in\mathcal E$ throughout its duration.
Every data codeword lies in $\mathcal P_{\mathcal E}$ by assumption, and $\bm0\in\mathcal P_{\mathcal E}$ because the minimum-norm allocation itself lies in $[u_{\rm lo},u_{\rm hi}]$ over $\mathcal E$.
During a transition from $\bm q_a$ to $\bm q_b$, \eqref{eq:half_cosine_transition} gives $\bm q=(1-\eta)\bm q_a+\eta\bm q_b$ with $0\leq\eta\leq1$.
Since $\mathcal P_{\mathcal E}$ is convex, $\bm q\in\mathcal P_{\mathcal E}$ throughout every packet transition.
Equation~\eqref{eq:admissible_nullspace_region} then ensures that $\bm u_0(\chi)+\bm T_N\bm q$ remains in $[u_{\rm lo},u_{\rm hi}]$ for every rotor.
By the definitions of $u_{\rm lo}$ and $u_{\rm hi}$, these bounds satisfy both the actuator magnitude limits and the receiver BPF operating range.

During a holding interval, $\dot{\bm q}=\bm0$, so $\dot{\bm u}=\dot{\bm u}_0$ and the rate bound follows from the definition of $\mathcal E$.
For an ordered transition from $\bm q_a$ to $\bm q_b$, differentiating \eqref{eq:half_cosine_transition} gives $\dot u_i=\dot u_{0,i}+\dot\eta z_i(\bm q_a,\bm q_b)$ with $0\leq\dot\eta\leq\pi/(2T_{\rm t})$.
If $z_i(\bm q_a,\bm q_b)>0$, the definition of $r_i^+$ in \eqref{eq:input_rate_reserves} and $T_{\rm t}\geq T^{\rm req}(\bm q_a,\bm q_b)$ ensure that the positive transition contribution does not exceed the available upper rate margin.
If $z_i(\bm q_a,\bm q_b)<0$, the same argument with $r_i^-$ protects the lower rate limit.
The zero case adds no transition rate.
Since $T_{\rm req}(\mathcal C_J)$ is the maximum over every ordered transition that can occur in the packet, \eqref{eq:input_rate_bound} holds throughout the complete packet.
\end{proof}

\end{document}